\documentclass[12pt]{article}
\usepackage[margin=2.5cm]{geometry}  % add also "showframe" options  

\usepackage[margin=2.5cm]{geometry}  % add also "showframe" options  
\usepackage{epsfig, graphics}

\usepackage{subcaption}
\usepackage{setspace} 
\usepackage{caption}
\usepackage{booktabs}
\usepackage{amsfonts}
\usepackage{amssymb}
\usepackage{amsmath}
\usepackage[utf8]{inputenc}
\usepackage{subcaption}

\usepackage[authoryear,round]{natbib}
\providecommand{\harvardurl}[1]{\url{#1}}

\usepackage{xcolor}
\usepackage{multirow}
\usepackage{amsmath}
\usepackage{graphicx}
\usepackage{tikz}
\usepackage{circuitikz}
\usetikzlibrary{arrows,shapes,positioning}
\usepackage{graphicx,psfrag,epsf}
\usepackage{enumerate}
\usepackage{url} % not crucial - just used below for the URL 
\usepackage{siunitx}
\usepackage{float}
\usepackage{algorithm}
\usepackage{algorithmic}
\usepackage{amsmath}
\usepackage{amssymb}
\usepackage{graphicx}
\newcommand{\nin}{\noindent}

\def\bkR{{\rm I\kern-.17em R}}

\def \1n{1\hskip -3pt \mbox{N}}

\newfont{\bbf}{cmbx12 scaled 1435}

\begin{document}
\setlength{\baselineskip}{.26in}
\thispagestyle{empty}
\renewcommand{\thefootnote}{\fnsymbol{footnote}}
\vspace*{0cm}
\begin{center}

\setlength{\baselineskip}{.32in}
{\bbf Generalized Covariance Online Estimator and Sample Split Inference}  \\
\vspace{0.5in}

\large{Preliminary Draft}
\\

\vspace{0.5in}

\large{Joann Jasiak}\footnote{York University, 
e-mail:{\it jasiakj@yorku.ca}}, \large{ Aryan Manafi Neyazi }\footnote{University of Guelph, e-mail: {\it aneyazi@uoguelph.ca }\\}

\setlength{\baselineskip}{.26in}

 \vspace{0.4in}

This version: \today\\

\medskip

\vspace{0.3in}
\begin{minipage}[t]{12cm}
\small
\begin{center}
Abstract \\
\end{center}
We introduce a Generalized Covariance Online (GCovOnline) estimator with Stochastic Gradient Descent (SGD) algorithm
for the estimation of dynamic nonlinear models from streaming and potentially large datasets in real time.  For online inference, we propose
a sample split-based Generalized Covariance (GCov) test with a test statistic computed from partially overlapping training and test sets. In application to collected and stored datasets of observations on multivariate time series, this method provides GCov test statistics with a known limiting $\chi^2$ distribution for any consistent estimator of the model. In online applications to streaming data, the sample split improves the inference and adjusts the online GCov test statistic for departures from the limiting $\chi^2$ distribution.  The approach is illustrated by simulations.

\bigskip

\end{minipage}

\end{center}
\renewcommand{\thefootnote}{\arabic{footnote}}
\doublespacing
\newpage

\newpage

\section{Introduction}

We introduce a Generalized Covariance Online (GCovOnline) estimator with a Stochastic Gradient Descent (SGD) algorithm
for the estimation of dynamic nonlinear models from streaming and potentially large datasets in real time. The  GCovOnline extends the semi-parametric GCov estimator of \cite{gourieroux2023generalized}, which has been used in applications to dynamic nonlinear models estimated from stored datasets [see e.g. \cite{giancaterini2026regularized}, \cite{cubadda2024optimization}
\cite{neyazi2025generalized}, \cite{de2025forecasting}, 
\cite{de2026laurent}], 
\cite{christiaens2026nonfundamentalness}.

This paper contributes to the literature on nonlinear time series estimation from streaming data based on extensions of estimators introduced earlier in econometrics [cite  Francisco Blasques, Christian Francq, and Sébastien Laurent
"Quasi Score-Driven Models" (Journal of Econometrics, Vol. 234, Issue 1, pp. 251–275, 2023; ]  and \cite{chen2025sgmm}).
Our GCovOnline estimator 
is based on the Stochastic Gradient Descent (SGD) algorithm combined with Polyak-Ruppert averaging and a Munro-Robbins updated inverse of the autocovariance matrix at lag 0.

The GCovOnline can be compared to the extension of the Generalized Method of Moments (GMM), called Stochastic GMM (SGMM) and introduced by \cite{chen2025sgmm}) for independently and identically distributed (iid) data. In the context of GMM, problems arise with overidentified models. Specifically, \cite{chen2025sgmm} rely on a two Stage Least Square (2SLS) approximation of the GMM objective function and use a generalized inverse updating in the online algorithm called Stochastic Approximation (SA). The GCov estimator does not require this type of approximation as it shares common characteristics not only with the class of method of moment estimators, but also with the class of M-estimators. Specifically, it uses past errors as "instruments" instead of exogenous variables, which solves the issue of dimensional incompatibilty of matrices that arises in GMM. Moreover, the GCov has a "score" function, like an M-estimator, that can be easily updated by the SGD algorithm. Both of these characteristics simplify the online extension of the GCov to streaming dataset. The GCovOnline is applicable to either iid processes or strictly stationary serially correlated processes. We use the results of \cite{benveniste1987algorithmes, benveniste2012adaptive} to show the consistency and asymptotic normality of GCOvOnline.  

For online inference, we propose
a sample split-based Generalized Covariance (GCov) test with a test statistic computed from partially overlapping training and test sets. This approach extends the sample split approach of Davis and Fernandez (2025).
In application to collected and stored datasets, this method provides GCov test statistics with a known limiting $\chi^2$ distribution for any consistent estimator applied to the model and used to produce the residuals. We show how the results of Davis and Fernandez (2025) can be generalized to multivariate processes and illustrate them using stored data. In online applications to streaming data, the sample split improves the inference and adjusts the online GCov test statistic for departures from the limiting $\chi^2$ distribution.  The approach is illustrated by simulations.

The following notation is used. For any $m \times n$ matrix $A$ whose $j$th column is $a_j, \; j= 1, . . ., n$, $vec(A)$ will denote the column vector of dimension $mn$ defined as: 
$$vec(A) = (a_1'...,a_j',...,a_n')',$$
 
\nin where the prime denotes transposition. For any two matrices $A \equiv (a_{ij})$ and $B$, the Kronecker product $(A \otimes B)$ is the block matrix having $a_{ij}B$ for its $(i,j)$th block.

The paper is organized as follows. Section 1 presents the sample split approach of \cite{davis2025sample} to GCov in the context of multivariate analysis. Section 2 reviews the GCov estimator and its asymptotic properties. Section 3  illustrates the application of the GCov estimator to sample split inference from stored data. Section 4 introduces the SGD algorithm for online GCov estimation to streaming data. Section 5 presents simulations that illustrate the application of GCovOnline to streaming data and sample split-based inference on GCovOnline. Appendices A-D contain technical comments.

\setcounter{equation}{0}\def\theequation{2.\arabic{equation}}

\setcounter{equation}{0}\def\theequation{2.\arabic{equation}}

\section{The Framework}

Let us consider a sequence of observations $(y_t)$ on a strictly stationary process of dimension $n$ satisfying a semi-parametric model:
\begin{equation}
g(Y_{-\infty:t}; \theta_0) = U_t, \; \forall t
\end{equation}

\nin where $g$ is a known function, $(U_t)$ is an i.i.d. sequence with zero mean, and finite variance $\Sigma$ and the true unknown parameter vector is $\theta_0 \in \Theta$  for some compact set $\Theta \subset \mathbf{R}^J$.
We assume that the model is invertible with respect to $(Y_t)$ and can be written as:

$$Y_t = h(U_{-\infty:t}; \theta_0), \forall t$$

\nin where $U_{-\infty:t}$ denotes the infinite sequence $(U_{t-k})_{k=0}^{\infty}$. This framework includes, for example, univariate processes  with finite memory such as the ARMA(p,q) and VAR(1) models of $Y_t$ with errors $U_t$.

For $\theta$, which denotes the model parameter, we have $U_t(\theta) := g(Y_{-\infty:t}; \theta)$.
For an estimate $\theta^+$ of $\theta$, we define the unobserved residual at time $t$ by $\tilde{U}_t :=U_t(\theta^+) = g(Y_{-\infty:t}; \theta^+)$ [\cite{davis2025sample}]. Since $Y_t$ is not observed for $t \leq 0$, we obtain as residuals $\hat{U}_t(\theta^+) = g(X_{-\infty:t}; \theta^+)$, where $X_t=Y_t$ for $t \geq 1$ and $X_t=0$ for $t \leq 0$.

\subsection{The GCov Estimator}

Let us consider a sample of observations on a finite-memory process satisfying the assumptions of semi-parametric model (2.1):

\begin{equation}
g(\underline{Y_t}; \theta) = U(\theta), \; t=1,...,T
\end{equation}

\nin where $\underline{Y_t}$ denotes $Y_{t-p:t}$ and $p$ is an integer.
The GCov estimator of $\theta$ in this model is defined as: 
\begin{equation}
\hat{\theta}_T(H) = Arg min_{\theta} \sum_{h=1}^H Tr [ \hat{R}^2(h, \theta)],
\end{equation}

\nin where $h=1,...,H$ denotes the lag,
\begin{equation}
\hat{R}^2(h, \theta) = \hat{\Gamma}(h;\theta) \hat{\Gamma}(0, \theta)^{-1} \hat{\Gamma}(h; \theta)' \hat{\Gamma}(0;\theta)^{-1}, 
\end{equation}

\nin and $\hat{\Gamma}(h;\theta)$ is the sample covariance between $g(\underline{Y_t}; \theta)$ and $g(\underline{Y_{t-h}}; \theta)$\footnote{In the formula of sample autocovariances divisor $\frac{1}{T}$ needs to be used instead of $\frac{1}{T-h}$ to ensure that the
sequence of multivariate autocovariance remains positive, i.e. such that $\sum_k \sum_h \alpha_h'
\Gamma(h-k) \alpha_k \geq 0$, for any sequence of vectors $\alpha_h$.}. 

The GCov estimator has no closed-form expression, except for special cases such as the unconstrained causal VAR model, where the GCov estimates of the autoregressive coefficients are equivalent to the OLS estimates obtained equation by equation.

\medskip
\nin {\it  Remark 1:} Let us consider $H=1$ and assume that parameter $\theta$ is of dimension $dim \theta = K^2$. This is the just identified case, when $\hat{\theta}_T$ is the solution of:
$$Tr \, \hat{R}^2(1; \hat{\theta}_T) = 0 \iff \hat{R}^2(1; \hat{\theta}_T) =0 \iff \hat{\Gamma}(1; \hat{\theta}_T) = 0.$$

\medskip
\nin {\it  Remark 2:} If $(U_t)$ has no finite fourth-order moment, the model (2.1) can be replaced by a transformed model (possibly of higher dimension $K=J \times n$):

\begin{eqnarray}
a_j[g(Y_{t-p:t}; \theta)] & = & a_j(U_t), \;\; j=1,....,J \\
\iff a  [g(Y_{t-p:t}; \theta)] & = & a(U_t)=V_t
\end{eqnarray}

\nin where $a_1,...,a_J$ are nonlinear transformations, so that the transformed errors $a_j(U_t)$ have finite fourth-order moments. Then, the GCov estimator depends on the selected number of lags $H$ and the selected transformation $a$. Transformations commonly used in practice include power transformations and power transformations weighted by decreasing exponentials [\cite{gourieroux2023generalized}, \cite{jasiak2026gcov}].

\subsection{Asymptotic Properties of the GCov Estimator} 

Let the objective function be denoted by:

$$L_T (\theta) = \sum_{h=1}^H Tr \, \hat{R}^2 (h; \theta)$$. 

\nin [\cite{gourieroux2023generalized}]. Under the strict stationarity of process $(Y_t)$ and the existence of second-order moments of $g(\underline{Y_t}, \theta)$, the sample autocovariances $\hat{\Gamma}(h; \theta)$ tend with $T$ to their theoretical counterparts $\Gamma(h; \theta)$ and, if $\Gamma(0; \theta)$ is invertible for $\theta \in \Theta$, then
$L_T(\theta)$ tends to:
\begin{equation}
L_{\infty}(\theta) = \sum_{h=1}^H Tr \, [R^2 (h; \theta)].
\end{equation}

\nin If model (2.1) is well-specified, we have $L_{\infty}(\theta_0) = 0$ and then the true value is the minimizer $\theta_0 = Arg min_{\theta} L_{\infty}(\theta)$. More specifically, \cite{gourieroux2023generalized} [Proposition 1] show that under Assumption A1 given in Appendix 1, if $\theta = \theta_0$ is the unique minimizer of the limiting objective function $L_{\infty}(\theta)$, then there exists a measurable GCov estimator $\hat{\theta}_T$ that is weakly consistent of $\theta_0$.

Under additional assumption A.2 given in Appendix 1,
the GCov estimator satisfies the first-order conditions (FOC):
\begin{equation}
\frac{\partial L_T(\hat{\theta}_T)}{\partial \theta} = 0 \iff \sum_{h=1}^H \frac{\partial \, Tr \, \hat{R}^2 ( h; \hat{\theta}_T)}{\partial \theta} = 0.
\end{equation}

\nin where
\begin{eqnarray}
\frac{\partial \, Tr \, \hat{R}^2 ( h; \hat{\theta}_T)}{\partial \theta_j} & = & 2 \, Tr \, [ \hat{\Gamma}(0; \hat{\theta}_T) ^{-1} \hat{\Gamma}(h; \hat{\theta}_T)' \hat{\Gamma}(0; \hat{\theta}_T)^{-1} \frac{\partial \hat{\Gamma}(h; \hat{\theta}_T)}{\partial \theta_j}  \nonumber\\
& - & Tr\, \{ [ \hat{\tilde{R}}^2 (h; \hat{\theta}_T) \hat{\Gamma}(0; \hat{\theta}_T)^{-1} + \hat{\Gamma}(0; \hat{\theta}_T)^{-1} \hat{R}^2(h; \hat{\theta}_T)]
\frac{\partial \hat{\Gamma}(0; \hat{\theta}_T)}{\partial \theta_j} \},
\end{eqnarray}

\nin for $j=1,...,J = dim \theta$ and $\hat{\tilde{R}}^2 = \hat{\Gamma}(0; \hat{\theta}_T)^{-1} \hat{\Gamma}(h; \hat{\theta}_T)' \hat{\Gamma}(0; \hat{\theta}_T)^{-1} \hat{\Gamma}(h; \hat{\theta}_T)$.

\medskip

\nin {\it Remark 3:} When $K=1$,   $R^2 (h; \theta) = \rho^2(h;\theta)$ is a scalar and the FOC become:
\begin{equation}
\sum_{h=1}^H [ \hat{\rho}(h; \theta)^2 [ \frac{ d \, log \hat{\gamma}(h; \theta)}{d \theta} -
\frac{ d \, log \hat{\gamma}(0; \theta)}{d \theta}] = 0.
\end{equation}

\nin Let us now consider $H=1$ and expand the first-order conditions in a neighborhood of $\theta_0$. We get:
\begin{eqnarray*}
\frac{d L_T (\hat{\theta}_T)}{d \theta} & = & 0 \\
& \iff & \sqrt{T} \frac{d L_T (\theta_0)}{d \theta} + \frac{d^2 L_T (\theta_0)}{d \theta d \theta'} \sqrt{T} (\hat{\theta}_T - \theta_0) = o_p(1).
\end{eqnarray*}

\nin When $T$ tends to infinity, we have:
$$ \sqrt{T} \frac{d L_T (\theta_0)}{d \theta} = A(\theta_0) \sqrt{T} vec \hat{\Gamma}(1; \theta_0)' + o_p(1),$$
\nin and
$$ \frac{d^2 L_T (\theta_0)}{d \theta d \theta'}  = \frac{d^2 L_{\infty} (\theta_0)}{d \theta' d \theta} \equiv - J(\theta_0) + o_p(1), $$

\nin where $J(\theta_0)$ and $A(\theta_0)$ are:

\begin{equation}
J (\theta_0)  = - 2  \frac{\partial vec \Gamma(1; \theta_0)'}{\partial \theta} [\Gamma (0; \theta_0)^{-1}  \otimes   
\Gamma (0; \theta_0)^{-1} ] \frac{\partial vec \Gamma(1; \theta_0)}{\partial \theta'}. 
\end{equation}

\begin{equation}
A(\theta_0) = 2 \frac{\partial vec \Gamma(1; \theta_0)'}{\partial \theta} \left[\Gamma(0; \theta_0)^{-1} \otimes \Gamma(0; \theta_0)^{-1}\right].
\end{equation}

\nin \cite{gourieroux2023generalized}, Proposition 2 show that under Assumptions A.1 and A.2 and if $\partial vec \Gamma(1;\theta_0)/ \partial \theta'$ is of full column rank, the GCov estimator converges at speed $1/\sqrt{T}$ and we have:

\begin{equation}
\sqrt{T} (\hat{\theta}_T - \theta_0) = J(\theta_0) ^{-1} A(\theta_0)\sqrt{T} vec \hat{\Gamma}(1; \theta_0)' + o_p(1),
\end{equation}

\nin where $J(\theta_0)$ is  invertible (a local  identification condition).

In general, for any $H,K$, \cite{gourieroux2023generalized} show that the GCov estimator is asymptotically normally distributed:
$$\sqrt{T} (\hat{\theta}_T - \theta_0) \sim N[0, \Omega(\theta_0)^{-1}],$$

\nin where
\begin{equation}
\Omega(\theta_0) = \sum_{h=1}^H [\frac{\partial vec \Gamma (h, \theta_0)'}{\partial \theta}
[\Gamma(0; \theta_0)^{-1} \otimes \Gamma(0; \theta_0)^{-1} ] \frac{\partial vec \Gamma (h, \theta_0)}{\partial \theta'}].
\end{equation}

\medskip
\nin The condition of invertibility of $\Omega(\theta_0)$ is a local identification condition:
$$Rk \, \left[ \frac{\partial vec \Gamma (1, \theta_0)'}{\partial \theta},..., \frac{\partial vec \Gamma (H, \theta_0)'}{\partial \theta} \right] = dim \, \theta, $$

\nin that ensures that the $H$ first autocovariances are locally fully informative about $\theta_0$.

\medskip

\nin  In the univariate framework $K=1$, we get:
$$\sqrt{T} (\hat{\theta}_T - \theta_0) \sim N \left\{ 0, \gamma(0; \theta_0)^2 [ \sum_{h=1}^H \frac{\partial \gamma(h; \theta_0)}{\partial \theta} \frac{\partial \gamma(h; \theta_0)}{\partial \theta'}]^{-1}\right\}.$$

\subsection{Martingale Difference Sequence Condition}

Consider the $\sigma$-algebra generated by $\{Y_k, k \leq t\}$ and denoted by ${\cal F}_{t}$ and the parameter estimate $\hat{\theta}$ of the form

\begin{equation}
\sqrt{T} (\hat{\theta}_T - \theta_0) = \frac{1}{\sqrt{T}} \sum_{t=1}^T m(U_{-\infty:t}; \theta_0) + o_p(1)
\end{equation}

\nin where $m$ is a vector-valued function of $Y_{-\infty:t}$ such that:

\begin{equation} 
E[m(U_{-\infty:t}; \theta_0)|{\cal F}_{t-1}] = 0,\;\;\;\;E[|m(U_{-\infty:t}; \theta_0)|^2] <\infty.
\end{equation}

\nin and $m(U_{-\infty:t}; \theta_0)_{t=1}^T$ is a  martingale difference sequence (mds).
By the martingale central limit theorem, (2.14) and (2.15) imply that

$$\sqrt{T}(\hat{\theta}_T - \theta_0) \stackrel{d}{\rightarrow}  Q$$

\nin where $Q$ is a random Gaussian vector with mean zero and variance
$E[m(U_{-\infty:t}; \theta_0) E[m(U_{-\infty:t}; \theta_0)']$.

Let us consider the GCov estimator and assume $H=1$ for ease of exposition. It follows from (2.11) that 

\begin{equation}
\sqrt{T} (\hat{\theta}_T - \theta_0) = C(\theta_0) \sqrt{T} vec \hat{\Gamma}(1; \theta_0)' + o_p(1)
\end{equation}

\nin where $C(\theta_0) = J(\theta_0)^{-1} A(\theta_0)$. Let us now examine if  $C(\theta_0) \sqrt{T} vec \hat{\Gamma}(1; \theta_0)$ satisfies the mds condition.

The terms in $vec \hat{\Gamma}(1; \theta_0)$ in a bivariate $Y_t$ are, for example,
as follows:

$$vec \hat{\Gamma}(1; \theta_0) = \left( \begin{array}{c} \frac{1}{T}\sum_{t=1}^T
 U_{1,t} U_{1,t-1} \\ \frac{1}{T}\sum_{t=1}^T U_{2,t}U_{1,t-1} \\ \frac{1}{T}\sum_{t=1}^T U_{1,t}U_{2,t-1} \\ \frac{1}{T}\sum_{t=1}^T U_{2,t}U_{2,t-1}  \end{array} \right) = \frac{1}{T} \, vec \, U_t U_{t-1}' $$

\nin where by the LLN each term converges almost surely to the limiting expectation. 

\medskip
\nin {\bf Proposition 1:} When errors $U_t$ in model (2.1) are  iid, $C(\theta_0) \sqrt{T} vec \hat{\Gamma}(1; \theta_0)$ satisfies:

\begin{equation} 
E[C(\theta_0) \sqrt{T} vec \hat{\Gamma}(1; \theta_0)|{\cal F}_{t-1}] = 0,\;\;\;\;E[||C(\theta_0) \sqrt{T} vec \hat{\Gamma}(1; \theta_0)||^2] <\infty.
\end{equation}

\nin where $||.||$ denotes the Euclidean norm, and is a martingale difference sequence.

Proof: Let us consider the filtration ${\cal F}_{t-1}^U = U_{t-1}, U_{t-2},...$ generated by past errors. When the model is pure causal (or pure noncausal in reversed time) and reversible then $U_t$ is measurable with respect to  ${\cal F}_{t-1}$. Moreover, ${\cal F}_t^U = {\cal F}_t$. It follows that for the iid errors $U_t$ we have

$$E[U_t | {\cal F}_t^U] = E[U_t | {\cal F}_t] =0$$

\nin and by the assumption on the model errors $E[||U_{t}||^2] < \infty$. Then, we need to show that the products of errors are mds:
Let us consider $U_{i,t} U_{k,t-1}$ for any $i,k = 1, \dots, K$. Its conditional expectation is:
$$
E[U_{i,t} U_{k,t-1} \mid \mathcal{F}_{t-1}] = U_{k,t-1} \, E[U_{i,t} \mid \mathcal{F}_{t-1}] = E[U_{i,t} \mid \mathcal{F}_{t-1}] = E[U_{i,t}] = 0$$

\nin because $U_t$ is i.i.d., the current shock $U_{i,t}$ is independent of the past information $\mathcal{F}_{t-1}$ and the conditional expectation is equal to the marginal expectation:
$$
E[U_{i,t} U_{k,t-1} \mid \mathcal{F}_{t-1}] = U_{k,t-1} \cdot 0 = 0 \quad a.s.
$$
This proves that $U_{i,t} U_{k,t-1}$ for any $i,k = 1, \dots, K$ is a martingale difference sequence. 

For the variance condition, since $U_t$ is an i.i.d. sequence, $U_{i,t}$ and $U_{k,t-1}$ are independent random variables. The expectation of their squared product gives:
$$
E[|U_{i,t} U_{k,t-1}|^2] = E[|U_{i,t}|^2] \, E[|U_{k,t-1}|^2]
$$

\nin Hence, 
$$E[U_{i,t} U_{k,t-j} | {\cal F}_t] = E[[U_{i,t}  | {\cal F}_t] U_{k,t-j}] = 0 \;\; \mbox{and} \;\; E[|U_{i,t} U_{k,t-j}|^2]< \infty, \;\;\forall j \geq 1$$ \hfill

Since $U_{i,t} U_{k,t-1}$ for any $i,k = 1, \dots, K$ is a stationary mds with finite variance, the standard Martingale Central Limit Theorem (CLT) applies to its normalized sum $\sqrt{T} \, \text{vec} \hat{\Gamma}(1; \theta_0)$. \hfill $\square$

\medskip

The above results can be easily generalized to $h>1$, since a sum of martingales is a martingale. Proposition 1 indicates that the GCov estimator shares common characteristics with the class of M-estimators. As mentioned in the previous section,
the GCov estimator $\hat{\theta}_T$ has an asymptotically normal distribution given in \cite{gourieroux2023generalized}
$$\sqrt{T}(\hat{\theta}_T - \theta_0) \stackrel{d}{\rightarrow}  Q$$

\nin where $Q$ is a random Gaussian vector with mean zero and variance
$\Omega(\theta_0)^{-1}$ given in (2.14).

\subsection{Residual-Based Multivariate Portmanteau Statistic}

The asymptotic expansions given above can be used to derive the asymptotic properties of the residual-based multivariate portmanteau test statistic when $\theta$ is replaced by the GCov estimator. The test statistic is:
\begin{equation}\label{teststat}
\hat{\xi}_T (H) = T L_T ( \hat{\theta}_T).
\end{equation}

\nin Under the null hypothesis of correct specification, the test statistic $T L_T(\hat{\theta}_T)$ follows asymptotically the chi-square distribution: $\chi^2(K^2H - dim \theta)$ [\cite{gourieroux2023generalized}, Proposition 3]. 

In contrast, the asymptotic distribution of the GCov test statistic differs from $\chi^2(K^H - dim \theta)$
when a different estimator produces the residuals used to compute the GCov test statistic. \cite{jasiak2026gcov} propose a bootstrap test instead. 
The sample split method of \cite{davis2025sample} arises as a convenient alternative to the bootstrap test
when an estimator different from GCov is used to estimate the model satisfying the assumptions 1-3 of \cite{davis2025sample}. The next Section illustrates
that case in the context of the GCov test computed from the sample split residuals of an M-estimator.

\setcounter{equation}{0}\def\theequation{3.\arabic{equation}}

\section{Sample Split}

\cite{davis2025sample} propose a sample-splitting procedure which produces residuals that asymptotically behave as independent and identically distributed (iid) errors. These residuals are obtained by splitting the data as follows: i) the observations $Y_1,...,Y_{f_T}$ are used to estimate $\theta$; ii) the observations $Y_{T-l_n+1},...,Y_T$ are used to calculate the residuals based on the estimate $\hat{\theta}$.  \cite{davis2025sample} let the sample-splitting sequences be arbitrary nondecreasing sequences $\{ (f_T, l_T)\}_{T \geq 1}$ which tend to infinity with $T$ so that 
$f_T/T \rightarrow k_f$ and $l_T/T \rightarrow k_l$ for constants $0 < k_{f}, k_l \leq 1$. They show that the sample split $f_T= T/2$ and $l_T = T$ yields residuals with the same asymptotic properties as the iid errors. Next, these residuals can be used to compute $\chi$-square type-of test statistics (e.g. Liung-Box, Box-Pierce) for testing the specification of model (2.1), i.e., the hypothesis of iid errors. The advantage of the sample split approach is that the asymptotic distribution of such a test statistic is known and it is pivotal. The limitation of this procedure is considerably diminished power of the test. For this reason, there is no point in applying the sample split to a GCov test based on GCov-estimated residuals\footnote{recall that the GCov estimator is obtained by minimizing a chi-square criterion.}. However, there is an advantage in using the sample split when an M-estimator is used to estimate the model, and then the residuals are used to compute the GCov test statistic.

\subsection{GCov Specification Test}

 \cite{davis2025sample} consider the following assumptions. Assumption 1 requires an estimator $\hat{\theta}_T$ to satisfy the martingale conditions (2.14)-(2.15). By the martingale central limit theorem, (2.14) and (2.15) imply that

$$\sqrt{T}(\hat{\theta}_T - \theta_0) \stackrel{d}{\rightarrow}  Q$$

\nin where $Q$ is a random Gaussian vector with mean zero and variance
$E[m(U_{-\infty:t}; \theta_0) E[m(U_{-\infty:t}; \theta_0)']$.

\nin Moreover, \cite{davis2025sample} assume (Assumption 2) that the function $g$ in the invertible model (2.1) is continuously differentiable and that:

$$S_t(\theta)= \frac{\partial}{\partial \theta} g(Y_{-\infty:t}; \theta)$$

\nin and for some $\delta_0>0$ we have

$$E[ sup_{||\theta-\theta_0|| \leq \delta_0} ||S_0(\theta)||^2] < \infty$$

\nin Assumption 3 of \cite{davis2025sample}  is the following high-level assumption: 

$$\frac{1}{\sqrt{T}} \sum_{t=1}^T | \hat{U}_t(\theta_T^+) - \tilde{U}_t(\theta_T^+)|^k = o_p(1), \;\;\; k=1,2.$$

To continue using the sample split method of \cite{davis2025sample} in the context of the GCov estimator, we need an extension of their Theorem 1, which is the asymptotic normality of ACF, to the multivariate covariance we use in the GCov estimator. Here we show the asymptotic normality of the covariance matrix, evaluated on the last $l_T$ residuals estimated by the first $f_T$ observations. Let $V_t(\theta) = a[U_t(\theta)] - E[a(U_t)]$ denote the centered transformed
error (2.5), $V_t = V_t(\theta_0)$, and let
$$
\hat{\Gamma}^a_{l_T}(h;\hat{\theta}_{f_T}) = \frac{1}{l_T} \sum_{t=T-l_T+1}^{T}
\hat{V}_t\, \hat{V}_{t-h}',
$$
\nin be the sample autocovariance of the transformed sample split residuals, where
$\hat{V}_t$ is equal to $a[\hat{U}_t(\hat{\theta}_{f_T})]$ centered at its sample mean.

\medskip
\nin {\bf Proposition 2:} Let $\{Y_1,\ldots,Y_T\}$ be observations from model (2.1).
Let $\hat{\theta}_{f_T}$ be an estimator satisfying Assumption~1, and suppose that
Assumptions~2 and 3 hold for the transformed errors $a[U_t(\theta)]$ in
(2.4)--(2.5). Then for all $h > 0$,
\begin{equation}\label{thm1eq}
    l_T^{1/2}\,\mathrm{vec}\,\hat{\Gamma}^a_{l_T}(h;\hat{\theta}_{f_T})
    \xrightarrow{d} N\bigl(0,\,\Sigma_h\bigr),
\end{equation}
where
\begin{equation}\label{sigmah}
    \Sigma_h
    = \Gamma^a(0;\theta_0)\otimes\Gamma^a(0;\theta_0)
    + k_{\mathrm{ov}} \bigl( M_{1h} M_{2h}' + M_{2h} M_{1h}' \bigr)
    + k_{\mathrm{ra}}\, M_{1h}\,\mathrm{var}(Q)\,M_{1h}',
\end{equation}
with
\begin{eqnarray}
    M_{1h}
    & = & E\!\left[ \frac{\partial V_{-h}(\theta_0)}{\partial\theta'} \otimes V_0 \right]
    + E\!\left[ V_{-h} \otimes
      \frac{\partial V_0(\theta_0)}{\partial\theta'}\right], \label{M1h} \\
    M_{2h}
    & = & E\!\left[ (V_{-h} \otimes V_0)\, m(U_{-\infty:0};\theta_0)' \right], \label{M2h}
\end{eqnarray}
$\Gamma^a(0;\theta_0) = E[V_t V_t']$,
$\mathrm{var}(Q) = E[m(U_{-\infty:0};\theta_0)\,
m(U_{-\infty:0};\theta_0)']$, and $k_{\mathrm{ov}} = \lim_{T\to\infty}\max(0, f_T + l_T - T)/f_T$,
$k_{\mathrm{ra}} = k_l/k_f$ denote the limiting overlap coefficient and ratio, respectively.

Proof: See Appendix A.

\medskip
\nin {\bf Corollary 1:} Assume the conditions of Proposition 2 and
\begin{equation}\label{cond}
M_{2h} = - M_{1h}\, \mathrm{var}(Q).
\end{equation}
\nin Then
\begin{equation}\label{sigcor}
\Sigma_h = \Gamma^a(0;\theta_0)\otimes\Gamma^a(0;\theta_0)
+ (k_{\mathrm{ra}} - 2k_{\mathrm{ov}})\, M_{1h}\,\mathrm{var}(Q)\,M_{1h}' .
\end{equation}
\nin In particular, for $f_T = T/2$ and $l_T = T$,
$$
T^{1/2}\,\mathrm{vec}\,\hat{\Gamma}^a_{T}(h;\hat{\theta}_{T/2})
\xrightarrow{d} N\bigl(0,\, \Gamma^a(0;\theta_0)\otimes\Gamma^a(0;\theta_0) \bigr),
$$
\nin which is the asymptotic distribution obtained from the iid errors.

\medskip
\nin Proof: Substituting \eqref{cond} into \eqref{sigmah} gives \eqref{sigcor}. For
$f_T = T/2$ and $l_T = T$, we have $k_{\mathrm{ra}} = 2$ and $k_{\mathrm{ov}} = 1$.
\hfill $\square$

\medskip
\nin Condition \eqref{cond} is not implied by Assumptions 1--3. It depends on the
estimator and on the transformation $a$, and has to be verified case by case, as
in \cite{davis2025sample}. The next two corollaries give cases where it is
satisfied.

\medskip
\nin {\bf Corollary 2:} Let $\hat{\theta}_{f_T}$ be the GCov
estimator (2.2) computed with transformation $a$ and lags $1,\ldots,H$, and assume
the conditions of Proposition 2. Then condition \eqref{cond} is satisfied for $h=1,\ldots,H$, for any transformation $a$ and any distribution of the errors. Moreover, the GCov test statistic computed from the sample split residuals with the same $a$ and $H$ satisfies
\begin{equation}\label{chi}
\hat{\xi}_{l_T}(H) = l_T \sum_{h=1}^H Tr\, \hat{R}^2_{l_T}(h;\hat{\theta}_{f_T})
\xrightarrow{d}
\chi^2(K^2 H - dim\, \theta) + (1 + k_{\mathrm{ra}} - 2 k_{\mathrm{ov}})\, \chi^2(dim\, \theta),
\end{equation}
\nin where the two chi-square variables are independent.

Proof: See Appendix A.

\medskip
\nin For $f_T = l_T = T$, \eqref{chi} is the $\chi^2(K^2H - dim\, \theta)$ distribution of Section 2.3. For $f_T = T/2$, $l_T = T$, it is the $\chi^2(K^2 H)$ distribution obtained from the iid errors. Corollary 2 does not apply to lags $h > H$, for which $M_{2h} = 0$, or to a test based on a transformation different from the one used in estimation.

\medskip
\nin {\bf Corollary 3:} Let us consider
the conditional mean model
\begin{equation}\label{cm}
U_t(\theta) = Y_t - \mu(Y_{-\infty:t-1};\theta),
\end{equation}
\nin with Gaussian errors $U_t \sim N(0,\Sigma)$, and let $\hat{\theta}_{f_T}$ be the
Maximum Likelihood estimator. Assume the conditions of Proposition 2 for the two
transformations $a(u) = (u', (u^2)')'$, where
$u^2 = (u_1^2,\ldots,u_n^2)'$ and $K = 2n$. Then condition \eqref{cond} is satisfied
for all $h > 0$.

Proof: See Appendix A.

\medskip
The half--sample rule $f_T=\lfloor T/2\rfloor$, $l_T=T$
of Corollary~1 is thus only the corner $k_f=\tfrac12$; in particular, one is
not obliged to estimate on half of the data. Here are some examples in which each yields the same $\chi^2(K^2H)$ limit:

\begin{itemize}\itemsep2pt
\item $k_f=\tfrac12,\ k_l=1$: \ $f_T=\lfloor T/2\rfloor$, $l_T=T$ \ (Corollary~1).
\item $k_f=\tfrac23,\ k_l=\tfrac23$: \ $f_T=\lfloor 2T/3\rfloor$, $l_T=\lfloor 2T/3\rfloor$;
      estimation uses the first two thirds, the test the last two thirds, overlap $T/3$.
\item $k_f=\tfrac34,\ k_l=\tfrac12$: \ $f_T=\lfloor 3T/4\rfloor$, $l_T=\lfloor T/2\rfloor$;
      three quarters for estimation, half for testing.
\item $k_f=\tfrac56,\ k_l=\tfrac13$: \ $f_T=\lfloor 5T/6\rfloor$, $l_T=\lfloor T/3\rfloor$.
\end{itemize}

\nin The choice between these option determines the size and power of the test, which decreases with the number of observations used for the estimation.

\subsection{Simulations}

In this section, we provide simulations to illustrate the finite-sample properties of the sample split-based GCov test in a multivariate framework when the model is estimated from a method other than GCov.

We start by generating four simple bivariate Gaussian VAR(1) models simillar to one \cite{mahdi2012improved} used with  

$$\Phi_1
    =
    \begin{bmatrix}
       0.9  &  0.1 \\
       -0.6 & 0.4
    \end{bmatrix}
    ,
    \Phi_2
    =
    \begin{bmatrix}
       -1.5  &  1.3 \\
       -0.9 & 0.5
    \end{bmatrix}
    ,\Phi_3
    =
    \begin{bmatrix}
       0.4  &  0.1 \\
       -1 & 0.5
    \end{bmatrix}
    ,\Phi_4
    =
    \begin{bmatrix}
       0.3  &  0.5 \\
       0 & 0.3
    \end{bmatrix}
    ,
    \Sigma
    =
    \begin{bmatrix}
       1  &  0.5 \\
       0.5  &   1
    \end{bmatrix}
    .$$

\nin The number of observations are $T=500,1000,2000$, the number of replication is 1000. For estimation, we use Gaussian MLE. Then we use GCov test on the estimated residuals with $H=2$ and $K=2$ transformations including the residuals and squared residuals. We use two transformations to consider the cases where we do not know the true model. In this setting, the chi-square degree of freedom in sample splitting is $(NK)^2H=32$, and $k_f$ is the portion of the sample from the beginning that we used for the estimations. For all simulations, we used the full sample for testing. We also report the GCov test, which estimates with the full sample and tests with full sample so that the chi-square degree of freedom is $(NK)^2H-dim(\theta)=28$, which is the theoretical degrees of freedom
corrected for the estimation step.

%\begin{table}[htbp]
\begin{table}[H]
\centering
\caption{Empirical rejection frequencies (nominal size 0.05)}
\label{tab:rejection_frequencies}

\scalebox{0.8}{
\begin{tabular}{c ccccc ccccc}
\toprule
& \multicolumn{5}{c}{Model 1}
& \multicolumn{5}{c}{Model 3} \\
\cmidrule(lr){2-6} \cmidrule(lr){7-11}
$T$
& $k_f=1/4$ & $k_f=1/2$ & $k_f=3/4$ & $k_f=1$ & GCov Test
& $k_f=1/4$ & $k_f=1/2$ & $k_f=3/4$ & $k_f=1$ & GCov Test \\
\midrule
500  & 0.201 & 0.062 & 0.042 & 0.031 & 0.080
     & 0.233 & 0.066 & 0.045 & 0.027 & 0.069 \\
1000 & 0.177 & 0.054 & 0.035 & 0.029 & 0.078
     & 0.229 & 0.059 & 0.032 & 0.025 & 0.063 \\
2000 & 0.170 & 0.055 & 0.044 & 0.034 & 0.076
     & 0.218 & 0.055 & 0.035 & 0.029 & 0.061 \\
\midrule
& \multicolumn{5}{c}{Model 2}
& \multicolumn{5}{c}{Model 4} \\
\cmidrule(lr){2-6} \cmidrule(lr){7-11}
$T$
& $k_f=1/4$ & $k_f=1/2$ & $k_f=3/4$ & $k_f=1$ & GCov Test
& $k_f=1/4$ & $k_f=1/2$ & $k_f=3/4$ & $k_f=1$ & GCov Test \\
\midrule
500  & 0.232 & 0.072 & 0.043 & 0.031 & 0.080
     & 0.252 & 0.064 & 0.035 & 0.029 & 0.059 \\
1000 & 0.213 & 0.057 & 0.030 & 0.024 & 0.075
     & 0.254 & 0.055 & 0.034 & 0.023 & 0.058 \\
2000 & 0.217 & 0.060 & 0.034 & 0.029 & 0.073
     & 0.257 & 0.060 & 0.034 & 0.024 & 0.058 \\
\bottomrule
\end{tabular}
}
\end{table}

\nin We observe that the empirical size is closer to the nominal
for $k_f=1/2$ in all models. 

\section{Online GCov}

The online GCov estimation of dynamic model (2.1) from the SGD algorithm is feasible because the GCov shares common characteristics with the M-estimators, although it has been often compared to the Generalized Method of Moment (GMM) estimators in the existing literature. Moreover, the GCov 
estimator is optimally weighted, and the matrices $\Gamma(0;.)$ and $\Gamma(h;.)$ are of the same dimensions even if the number of autocovariance conditions is greater than the dimension of $\theta$. This is because the "instrument" in the GCov framework is a past error rather than an observed exogenous variable. This is in contrast to the GMM estimators for which the SGD algorithm cannot be developed because of dimensional incompatibility and non-invertibility of matrices caused by overidentification. Instead the SA (Stochastic Approximation) algorithm was introduced by \cite{chen2025sgmm} for iid observations, where a 2SLS approximation is used.

More specifically, the SGD algorithm is:

$$\theta_i = \theta_{i-1}  - \beta_i \frac{\partial}{\partial \theta} l_i(\theta_{i-1})
$$

\nin where $\beta_i$ is the step size of the algorithm, also called the "learning rate" such that $\beta_i = \beta_0 i^{-\alpha}$ with $\beta_0>0, \alpha \in (0.5,1)$,
 $\theta$ is the parameter, and $l_i(\theta)$ is a known real-valued function of the ith observation and $\theta$.  As long as $l_i(\theta_{i-1})$ is differentiable with respect to all parameters in $\theta$, the SGD is available to estimate $\theta$.
 
\subsection{Stochastic Gradient Descent (SGD)}

As long as $\partial vec \Gamma(h, \theta)/\partial \theta' $ is of full column rank and $\Gamma(0, \theta)$ is invertible, there exist a SGD algorithm that can be used to obtain the GCovOnline estimator from streaming data online.

\subsubsection{The Algorithm}

The SGD algorithm extends the classical Gauss algorithm for the optimization of an objective function of the type:

$$\theta_t = \theta_{t-1} - \beta_t \frac{\partial L_T(\theta_{t-1})}{\partial \theta}$$

\nin where $ L_T(\theta_{t-1})$ is an objective function, such as the log-likelihood function computed from $T$ stored observations, and which can be written as  $L_T(\theta_{t-1}) = \sum_{t=1}^T l_t(\theta_{t-1})$ and also
$ \frac{\partial L_T(\theta_{t-1})}{\partial \theta} = \sum_{t=1}^T \frac{\partial l_t(\theta_{t-1}) }{\partial \theta}$.

We need to show that the GCov objective function and its derivative can also be written as a sum of terms over $t=1,...,T$.

For the GCov objective function, we know from (2.8) that for a given $h$:
\begin{eqnarray*}
\frac{\partial L_T( h; \hat{\theta}_T)}{\partial \theta_j} & = & 2 \, Tr \, [ \hat{\Gamma}_T(0; \hat{\theta}_T) ^{-1} \hat{\Gamma}_T(h; \hat{\theta}_T)' \hat{\Gamma}_T(0; \hat{\theta}_T)^{-1} \frac{\partial \hat{\Gamma}_T(h; \hat{\theta}_T)}{\partial \theta_j} ] \nonumber\\
& - & Tr\, \{ [ \hat{\tilde{R}}_T^2 (h; \hat{\theta}_T) \hat{\Gamma}_T(0; \hat{\theta}_T)^{-1} + \hat{\Gamma}_T(0; \hat{\theta}_T)^{-1} \hat{R}_T^2(h; \hat{\theta}_T)]
\frac{\partial \hat{\Gamma}_T(0; \hat{\theta}_T)}{\partial \theta_j} \},
\end{eqnarray*}

\nin for $j=1,...,J = dim \theta$ and $\hat{\tilde{R}}_T^2 = \hat{\Gamma}_T(0; \hat{\theta}_T)^{-1} \hat{\Gamma}_T(h; \hat{\theta}_T)' \hat{\Gamma}_T(0; \hat{\theta}_T)^{-1} \hat{\Gamma}_T(h; \hat{\theta}_T)$, where subscripts $T$ were added to indicate which quantities are based on the sample of size $T$. Let us now consider $T \rightarrow \infty$. In the asymptotic theory of estimators obtained from algorithms, the Taylor series expansion of the objective function is computed in a neighborhood of a given $\theta$. If $\theta=\theta_0$, we observe that the first term is of order of $1/\sqrt{T}$, while the second one is of order $1/T$ and $\hat{\Gamma}_T(h, \theta_0)=0$.
Therefore, for $\theta$ in the neighborhood of $\theta_0$, the expansion simplifies to:
\begin{eqnarray*}
\frac{\partial L_T( h; \theta)}{\partial \theta_j}  & = & 2 \, Tr \, [ \hat{\Gamma}_T(0; \theta) ^{-1} \hat{\Gamma}_T(h; \theta)' \hat{\Gamma}_T(0; \theta)^{-1} \frac{\partial \hat{\Gamma}_T(h; \theta)}{\partial \theta_j} ] \\
&=&  2 \, Tr \, [\hat{\Gamma}_T(0; \theta) ^{-1} (\frac{\partial \hat{\Gamma}_T(h; \theta)}{\partial \theta_j})'  \hat{\Gamma}_T(0; \theta)^{-1} \hat{\Gamma}_T(h; \theta)] \\
& = & 2 \, Tr \, [\hat{\Gamma}_T(0; \theta) ^{-1} (\frac{\partial \hat{\Gamma}_T(h; \theta)}{\partial \theta_j})'  \hat{\Gamma}_T(0; \theta)^{-1} \frac{1}{T} \sum_{t=1}^T \gamma_t(h, \theta)] 
\end{eqnarray*}

\nin The online version is:
\begin{eqnarray*}
\frac{\partial L_T( h; \theta)}{\partial \theta_j} & \approx &  2 \, Tr \, [ \hat{\Gamma}_T(0; \theta) ^{-1} (\frac{\partial \hat{\Gamma}_T(h; \theta)}{\partial \theta_j})'  \hat{\Gamma}_T(0; \theta)^{-1} \tilde{\beta}_t \, \gamma_t(h, \theta)] \\
& = & \beta_t \, Tr \, [ \hat{\Gamma}_T(0; \theta) ^{-1} (\frac{\partial \hat{\Gamma}_T(h; \theta)}{\partial \theta_j})'  \hat{\Gamma}_T(0; \theta)^{-1} \gamma_t(h, \theta)] 
\end{eqnarray*}

\nin using $Tr(AB) = Tr(BA)$ and where $\gamma_t(h, \theta) = g(Y_t; \theta)g(Y_{t-h}; \theta)'$, $\beta=2\tilde{\beta}$. 

This approximation in the neighborhood of $\theta_0$ suggests  the following SGD filter:

\begin{equation}\label{eq:sgd}
\theta_t = \theta_{t-1}  - \beta_t \frac{\partial}{\partial \theta} l_t(\theta_{t-1})
\end{equation}

\nin where 
\begin{equation}\label{eq:sgdgrad}
\frac{\partial}{\partial \theta_j} l_t(\theta_{t-1}) =  \sum_{h=1}^H Tr \, [ \tilde{\Gamma}_t(0; \theta_{t-1}) ^{-1} (\frac{\partial \tilde{\Gamma}_t(h; \theta_{t-1})}{\partial \theta_{j}})'
 \tilde{\Gamma}_t(0; \theta_{t-1})^{-1} \gamma_t(h; \theta_{t-1})] 
\end{equation} 

\nin at each time $t$ and $j=1,...,p$.

\subsubsection{Multivariate model}

For dimensions $K>1$, the SGD (\ref{eq:sgd}) algorithm updates the gradient (\ref{eq:sgdgrad}) as follows. To update the derivative of matrix

%\begin{equation}\label{eq:matrix_grad}
%\frac{\partial \, l_t(\theta_{t-1}) }{\partial \theta_{j}} =  \sum_{h=1}^H Tr \, [ \hat{\Gamma}_t(0; \theta_{t-1}) ^{-1} \hat{\Gamma}_t(h; \theta_{t-1})' \hat{\Gamma}_t(0; \theta_{t-1})^{-1} \frac{\partial \hat{\Gamma}_t(h; %\theta_{t-1})}{\partial \theta_{j}} 
% \nonumber\\
%& - & Tr\, \{ [ \hat{R}_t^2 (h; \theta_{t-1}) \hat{\Gamma}_t(0; \theta_{t-1})^{-1} + \hat{\Gamma}_t(0; \theta_{t-1})^{-1} \hat{R}^2_t(h; \theta_{t-1})]
%\frac{\partial \hat{\Gamma}_t(0; \theta_{t-1})}{\partial \theta_{j}} \},
%\end{eqnarray}
%\end{equation}

%\nin where

$$\tilde{\Gamma}_t(h; \theta_{t-1})  = \frac{t-1}{t} \tilde{\Gamma}_{t-1}(h; \theta_{t-2})  + \frac{1}{t} g(Y_{t};\theta_{t-1})g(Y_{t-h}; \theta_{t-1})',$$

\nin we denote by $D_t(h)$ and by $D_{t-1}(h)$ the matrices $\frac{\partial \tilde{\Gamma}_t(h; \theta_{t-1})}{\partial \theta_{j}}$ and $\frac{\partial \tilde{\Gamma}_{t-1}(h; \theta_{t-2})}{\partial \theta_{j}}$, and we use
\begin{equation}
D_t (h) =  \frac{t-1}{t} D_{t-1}(h) +  \frac{1}{t} \left[\frac{\partial g(Y_{t}; \theta_{t-1})}{\partial \theta_j} g(Y_{t-h}; \theta_{t-1})' + g(Y_{t}; \theta_{t-1}) (\frac{\partial g(Y_{t-h}; \theta_{t-1})}{\partial \theta_j})'\right] 
\end{equation}

%$$\frac{\partial \hat{\Gamma}_t(0; \theta_{t-1})}{\partial \theta_{j}}  =  \frac{t-1}{t} \frac{\partial \hat{\Gamma}_{t-1}(0; \theta_{t-2})}{\partial \theta_{j}} +  \frac{1}{t} \left[\frac{\partial g(Y_{t}; \theta_{t-1})}{\partial \theta_j} g(Y_{t}; \theta_{t-1})' + g(Y_{t}; \theta_{t-1}) (\frac{\partial g(Y_{t}; \theta_{t-1})}{\partial \theta_j})' \right] $$

%\nin for $j=1,...,J = dim \theta$ and $\hat{\tilde{R}}_t^2 = \hat{\Gamma}_t(0; \hat{\theta}_{t-1})^{-1} \hat{\Gamma}_t(h; \hat{\theta}_{t-1})' \hat{\Gamma}_t(0; \hat{\theta}_{t-1})^{-1} \hat{\Gamma}_t(h; \hat{\theta}_{t-1})$.

\nin The above autocovariance matrices can be initialized at an Identity matrix.

The inverse $[\tilde{\Gamma}_t(0; \theta_{t-1})]^{-1}$, denoted by $C_t$, does not need to be recomputed, but instead updated at each iteration using the approach given in \cite{giancaterini2026regularized}, Online Supplement S.1
"Efficient Inverse Updating" as it is a symmetric positive definite matrix. The  algorithm based on the Sherman-Morrison formula [\cite{sherman1949adjustment,sherman1950adjustment}] is as follows.
Denote by $C_{t-1} = [\tilde{\Gamma}_{t-1}(0; \theta_{t-2})]^{-1}$
The inverse at iteration $t$ is:
\begin{equation}\label{eq:sherman_morrison}
C_t =  ((t-1)/t)(C_{t-1} - \frac{  C_{t-1} g(Y_t; \theta_{t-1}) g(Y_{t}; \theta_{t-1})' C_{t-1}  }{ (t-1)+ g(Y_t; \theta_{t-1})' C_{t-1}  g(Y_t; \theta_{t-1})  }), \;\; t \geq 2
\end{equation}

\nin with the starting value $C_1 = Id - g(Y_1) g(Y_1)'/(1+g(Y_1)' g(Y_1))$.
Using the symbols introduced above, we can rewrite equation (\ref{eq:sgdgrad}) as:
\begin{equation}\label{eq:sgdcomp}
\frac{\partial}{\partial \theta_j} l_t(\theta_{t-1}) =  \sum_{h=1}^H Tr [\, C_t D_t(h)' C_t \gamma_t(h; \theta_{t-1})] 
\end{equation} 

The SGD algorithm given above is designed with each iteration corresponding to one observation. Alternatively, it can also be applied with batch optimization where $t$ is an index of each consecutive batch of $K$ observations. The step size can be equal to one or to a multiple of batches, when the optimization is performed over a "window" containing multiple batches. The shuffling inside each batch or window is not allowed in the time series framework.

\subsubsection{Univariate model}
Specifically, the SGD algorithm is simple for $K=1$, discussed in Remark 3 with the gradient given in (2.10). The SGD is:

\begin{equation}\label{eq:sgduniv}
\theta_t = \theta_{t-1}  - \beta_t \frac{\partial}{\partial \theta} l_t(\theta_{t-1})
\end{equation}

\nin where 
\begin{equation} 
\frac{\partial}{\partial \theta}l_t(\theta_{t-1}) = \sum_{h=1}^H [ \tilde{\rho}_t (h; \theta_{t-1})^2 [ \frac{ \partial log \tilde{\gamma}_t(h; \theta_{t-1})}{\partial \theta} -
\frac{ \partial log \tilde{\gamma}_t(0; \theta_{t-1})}{\partial \theta}]
\end{equation}

\nin with  $\tilde{\rho}_t(h; \theta_{t-1}) = \gamma_t(h; \theta_{t-1})/\tilde{\gamma}_t(0; \theta_{t-1})$ and $\tilde{\gamma}_t(0; \theta_{t-1})  = \frac{t-1}{t} \tilde{\gamma}_{t-1}(0; \theta_{t-2}) + \frac{1}{t} g(Y_{t};\theta_{t-1})^2$. The derivatives are updated as follows:

\iffalse
of the following sample autocovariances and variances 

$$\tilde{\gamma}_t(h; \theta_{t-1})  = \frac{t-1}{t} \tilde{\gamma}_{t-1}(h; \theta_{t-2}) + \frac{1}{t} g(Y_{t};\theta_{t-1}) g(Y_{t-h}; \theta_{t-1})$$

$$\tilde{\gamma}_t(0; \theta_{t-1})  = \frac{t-1}{t} \tilde{}{\gamma}_{t-1}(0; \theta_{t-2}) + \frac{1}{t} g(Y_{t};\theta_{t-1})^2$$
\fi
$$\frac{ \partial log \tilde{\gamma}_t(h; \theta_{t-1})}{\partial \theta} = \frac{t-1}{t} \frac{ \partial log \tilde{\gamma}_{t-1}(h; \theta_{t-2})}{\partial \theta} + \frac{1}{t} \left[ \frac{1}{g(Y_{t};\theta_{t-1})} \frac{\partial g (Y_{t};\theta_{t-1})}{\partial \theta} + \frac{1}{g(Y_{t-h};\theta_{t-1})} \frac{\partial g(Y_{t-h};\theta_{t-1})}{\partial \theta} \right]$$
$$ \frac{ \partial log \tilde{\gamma}_t(0; \theta_{t-1})}{\partial \theta} = \frac{t-1}{t} \frac{ \partial log \tilde{\gamma}_{t-1}(0; \theta_{t-2})}{\partial \theta} + \frac{1}{t} \left[ \frac{2}{g(Y_{t};\theta_{t-1})} \frac{\partial g (Y_{t};\theta_{t-1})}{\partial \theta} \right]
$$
\nin assuming $g(Y_{t};\theta_{t-1}), g(Y_{t-h};\theta_{t-1})$ are different from 0.

\subsubsection{Asymptotic Properties of GCovOnline}

\nin {\bf Proposition 3} For a strictly stationary, geometrically ergodic  $Y_t$  that satisfies model (2.2)
and Assumptions B.1-B.4 given in Appendix B, the SGD solution $\theta_T$ converges to $\theta_0$ almost surely: $\theta_t \xrightarrow{a.s.} \theta_0$ as $T \rightarrow \infty$  

Proof: See Appendix B.

\medskip
Then, it is easy to see that in the vicinity of $\theta_0$, the GCovOnline satisfies the mds condition of Section 2.3.  Using for illustration the setup of Section 2.3, for $K=2$ and $H=1$ and for large $t$, we have:

$$\theta_t = \theta_{t-1} + \beta_t \, C(\theta_0) \left( \begin{array}{c} g(Y_{1,t};\theta_0) g(Y_{1,t-1};\theta_0) \\ g(Y_{2,t};\theta_0) g(Y_{1,t-1};\theta_0) \\ g(Y_{1,t};\theta_0) g(Y_{2,t-1};\theta_0) \\g(Y_{2,t};\theta_0) g(Y_{2,t-1};\theta_0) \end{array} \right), \; t \rightarrow \infty$$

\nin to compare with equation (2.16) and where $C(\theta_0) = J(\theta_0)^{-1}A(\theta_0)$. After sufficiently many steps $N$, we get

$$\theta_{t+N} = \theta_{t-1} +  C(\theta_0) \sum_{i=t}^{t+N} \beta_i \,  \left( \begin{array}{c} g(Y_{1,t};\theta_0) g(Y_{1,t-1};\theta_0) \\ g(Y_{2,t};\theta_0) g(Y_{1,t-1};\theta_0) \\ g(Y_{1,t};\theta_0) g(Y_{2,t-1};\theta_0) \\g(Y_{2,t};\theta_0) g(Y_{2,t-1};\theta_0) \end{array} \right), $$

\nin where the second term is a weighted sum of martingale differences. Under assumption B.1, this term converges by the Martingale Central Limit Theorem to a normal distribution as $T \rightarrow \infty$ .

Let us denote by $\gamma_t$ an mds term. We have:

$$E[\sum_{t=1}^T \beta_t \gamma_t| \underline{\gamma_{t-1}}] =0$$

\nin for each component of the vector and when $T \rightarrow \infty$

$$\sum_{t=1}^T \beta_t^2 Var( vec \, \gamma_t| \underline{\gamma_{t-1}}) \rightarrow Var_{asy} vec \, \hat{\Gamma}_t(1,\theta_0) \sum_{t=1}^T \beta_t^2$$

\nin It follows that if $\sum_{t=1}^T \beta_t=1$, the variance of the mds tends to $ Var_{asy} vec \, \hat{\Gamma}_t(1,\theta_0)$ and we get the asymptotic variance of GCovOnline:
$$J(\theta_0)^{-1}A(\theta_0)  Var_{asy} vec \, \hat{\Gamma}_t(1,\theta_0) A(\theta_0)' J(\theta_0)^{-1}$$ 

\nin which can be compred with the formula given in Lemma 1, Gourieroux, Jasiak (2023). Then, simplifications can arise between the matrices $J(\theta_0)$ and $I(\theta_0) = A(\theta_0)  Var_{asy} vec \, \hat{\Gamma}_t(1,\theta_0) A(\theta_0)'$ that could lead to equivalence of the asymptotic variance of the GCovOnline with the asymptotic variance of the semiparametrically efficient GCov estimator given in Gourieroux, Jasiak (2023), Proposition 3.

\medskip
\nin {\bf Proposition 4} For a strictly stationary, geometrically ergodic  $Y_t$  that satisfies model (2.2), the a.s. convergent SGD  solution $\theta_T$  is asymptotically normally distributed with mean 0 and a sandwich-form of asymptotic variance.

Proof: See Appendix C and formula (B.25) of asymptotic variance for the general case.

\subsection{Models of Interest}

The SGD algorithm requires finding a derivative of function $g(Y_t, \theta)$ with respect to $\theta$. The SGD is beneficial only if this derivative has a simple analytical expression. This holds in particular for the following models with iid errors:

a) linear AR and VAR models

b) nonlinear autoregressions such as: $y_t = y_{t-1}^2 \theta + u_t $, including potentially more lags and power functions

c) the DAR model: $y_t = y_{t-1} \theta_1 + \sqrt{y_{t-1} \theta_2}u_t $

d) nonlinear approximations such as:
$y_t = \sigma [ \theta_1 y_{t-1} + \theta_2 \sigma(\theta_3 y_{t-2} + \theta_4) + \theta_5]$, where $\sigma$ denotes a sigmoid (logit) function, or a tanh function encountered in the neural network literature.

\section{Sample Split-Based Inference}

Let us now consider online GCov estimation with  $f_T= T/2$ observations used to estimate the model by the SGD algorithm and $l_T = T$ observations used to compute the residuals to build test statistic and forecasts of future out-of-sample values of a process.

\subsection{SGD with sample split} 

 The SGD produces an estimator that converges at rate $\sqrt {\beta/T}$, for $\beta \in (0.5,1)$ instead of the classical rate $\sqrt{ 1/T}$.
 Therefore, the Polyak-Ruppert
averaging procedure can be used to recover the classical convergence rate by replacing $\hat{\theta}_t$ by $\bar{\hat{\theta}}_t = \frac{1}{t} \sum_{t=1}^t \hat{\theta}_t $.
 We can estimate $\theta$ from $\bar{\hat{\theta}}_{T/2}$ produced by the SGD and next compute the errors as

$$\hat{u}_t (\bar{\hat{\theta}}_{T/2}) = g(Y_{0:t}; \bar{\hat{\theta}}_{T/2}),\; t=1,...,T.$$

\nin Then, using the inverse formula we obtain the fitted values: 

$$\hat{Y}_t = g(\hat{u}_t (\bar{\hat{\theta}}_{T/2}); \bar{\hat{\theta}}_{T/2}), \; t=1,...,T  $$

\nin to be used for inference and testing the hypothesis of correct specification.

Another problem in online inference is that the asymptotic variance of GCovOnline is the unique solution to the continuous Lyapunov equation (B.20) and has a sandwich formula (B.25) without the Polyak-Ruppert averaging of online estimator. Hence, GCovOnline estimator does not necessarily have the same efficiency property as the GCov estimator computed from the stored data. For this reason, the GCovOnline test statistic can follow asymptotically a mixture of chi-square distributions instead of the known chi-square distribution. Then, the sample split offers a convenient adjustment of the test statistic, allowing us to recover a known limiting distribution and perform asymptotically valid tests.

In the following section, we illustrate the finite sample properties of GCovOnline and show how sample split improves the test properties.

\subsection{SGD Simulation Study}

We implement the GCovOnline presented in Section 4.1.

\subsubsection{Multivariate VAR(1)}

We consider the VAR Models defined in Section 3.2 and estimate these model by GCovOnline over 500 time steps. The estimation is replicated 1000 times. The densities of the coefficient estimates of the autoregressive matrix $\Phi$ of Model 1 given in Section 3.2 are shown in Figure 1.

\begin{figure}[H]
\centering  
\begin{subfigure}[b]{0.4\linewidth}
\includegraphics[width=\linewidth]{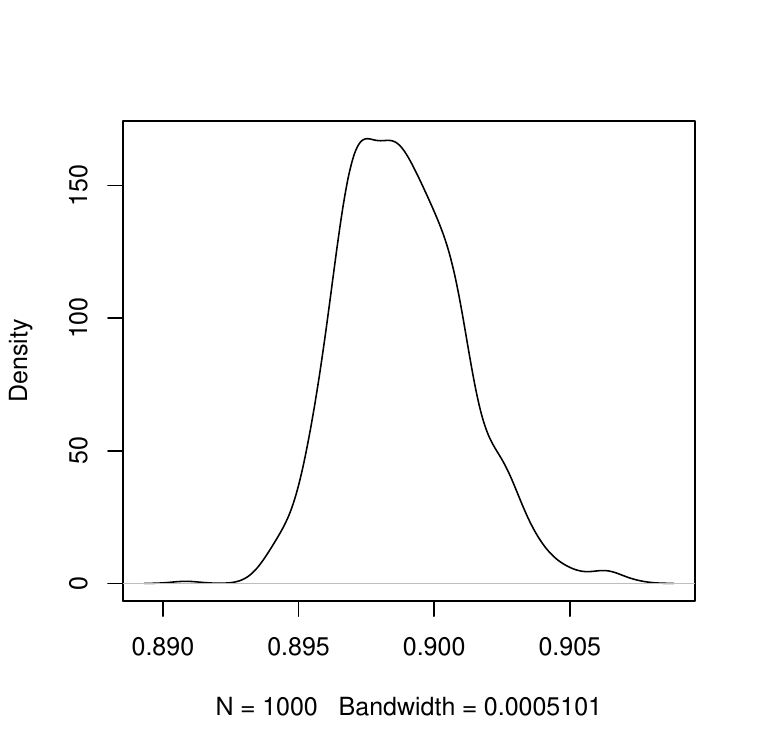}
     \caption{estimate of $\Phi_{11}$}
  \end{subfigure}
  \begin{subfigure}[b]{0.4\linewidth}
    \includegraphics[width=\linewidth]{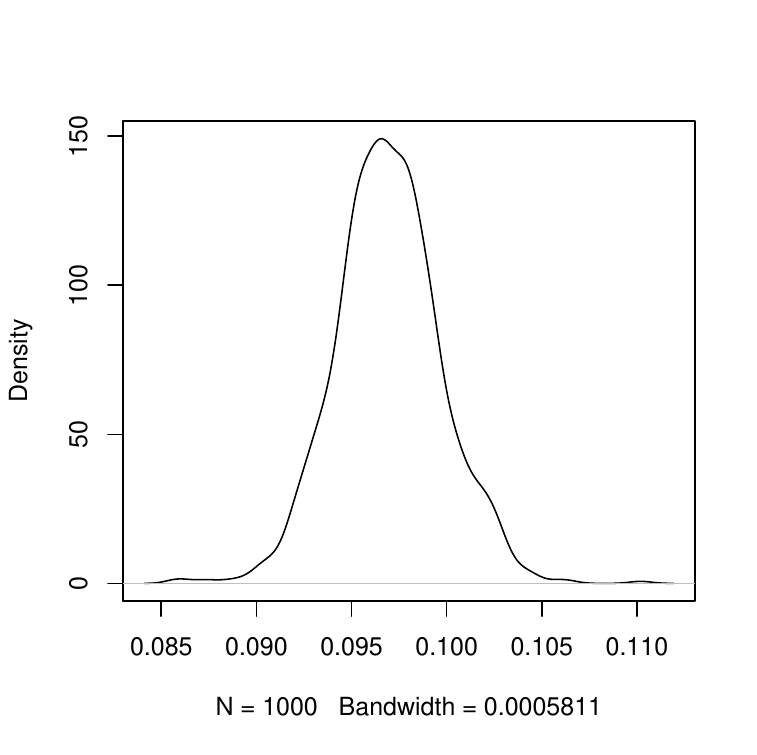}
    \caption{estimate of $\Phi_{12}$}
  \end{subfigure}
  \begin{subfigure}[b]{0.4\linewidth}
    \includegraphics[width=\linewidth]{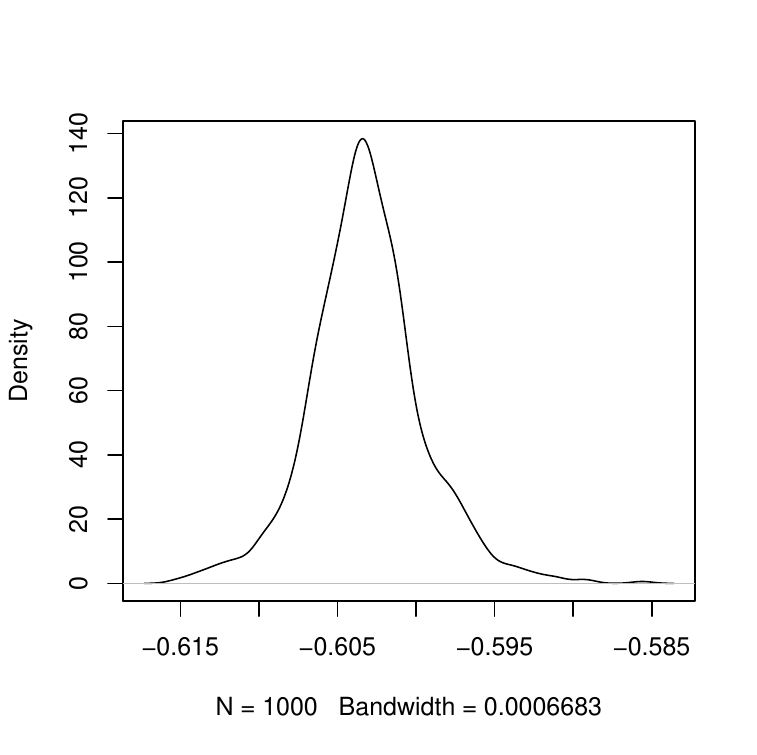}
    \caption{estimate of $\Phi_{21}$}
  \end{subfigure}
  \begin{subfigure}[b]{0.4\linewidth}
    \includegraphics[width=\linewidth]{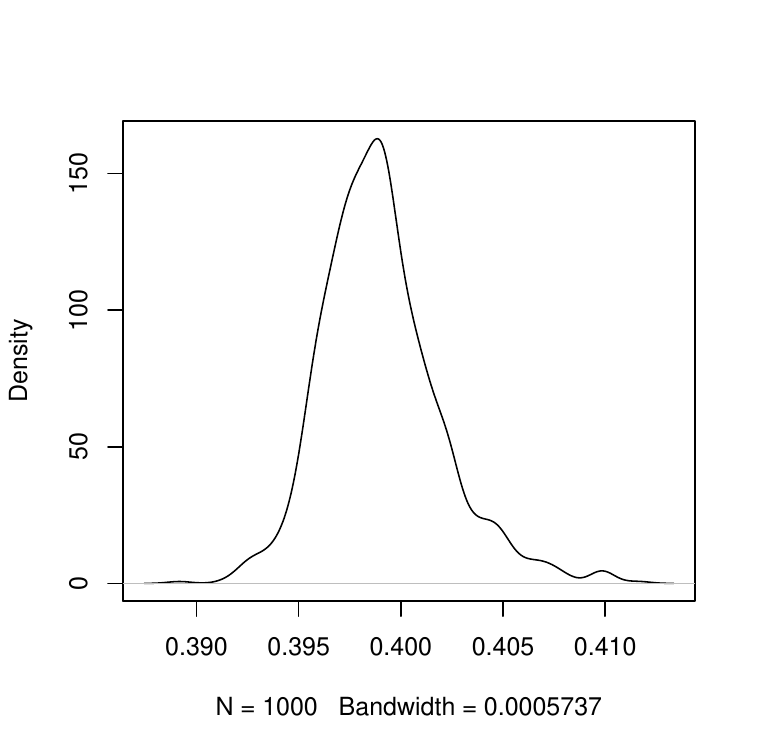}
    \caption{estimate of $\Phi_{2}$}
  \end{subfigure}
  \caption{Densities of GCovOnline Estimator of VAR Model 1}
 \end{figure}

\clearpage
The means of $\hat{\Phi}_{11}, \hat{\Phi}_{12}, \hat{\Phi}_{21}, \hat{\Phi}_{22}$ in Model 1 are 0.8988, 0.0969, -0.6031, 0.3990, respectively.
The estimation is performed without averaging. Table 2 summarizes the biases and standard deviations of GCOvOnline for Models 1-4 of Section 3.2.

\begin{table}[H]
\centering
\caption{Bias and SD of GCovOnline}
\label{sgdtable}
\begin{tabular}{|c|cc|cc|cc|cc|}
\hline 
Model &  \multicolumn{2}{c|}{$\hat{\Phi}_{11}$} & \multicolumn{2}{c|}{$\hat{\Phi}_{12}$} & \multicolumn{2}{c|}{$\hat{\Phi}_{21}$} & \multicolumn{2}{c|}{$\hat{\Phi}_{22}$} \\
& Bias & SD & Bias & SD & Bias & SD & Bias & SD \\
\hline 
1 & 0.0012 &  0.0022 & 0.0031 & 0.0027 & 0.0031 & 0.0033 & 0.0010 & 0.0026 \\
2 &  0.0002 & 0.0023 & 0.0025 & 0.0024 & 0.0024 & 0.0033 & 0.0001 & 0.0026 \\
3  & 0.0010 & 0.0017 &  0.0032 &  0.0035 &  0.0033 & 0.0021 &  0.0010 & 0.0027 \\
4 & 0.0009 & 0.0019 & 0.0033 & 0.0023 & 0.0033 & 0.0024 & 0.0009 & 0.0017 \\
\hline
\end{tabular}
\end{table}

\nin We observe that the biases are low.

Next, we perform the test of the null hypothesis of correct specification using the GCov test. The test statistic (\ref{teststat}) is evaluated from the residuals computed using the parameter estimates based on 500  steps, corresponding to the entire path, and from the parameter estimate obtained after 250 steps, corresponding to the sample split. From each set of residuals, we compute two test statistics (\ref{teststat}), statistic 1 for $H=3$ and statistic 2 for $H=5$. Next, the values of the test statistics are compared with the critical values of the chi-square at level 0.05. Under the traditional design, and under the null hypothesis of correct fit, the statistic (\ref{teststat}) is asymptotically $\chi^2(K^2H-dim(\theta))$ distributed, where $K=2$, $H=3$ for statistic 1 and  $H=5$ for statistic 2, and the number of parameters is 4. Under the sample split, and the null hypothesis of correct specification, statistic 1 and 2 are asymptotically $\chi^2(K^2H)$ distributed. The results are reported in Table 3.

\begin{table}[H]
\centering
\caption{Empirical rejection frequencies of GCov test (nominal size 0.05)}
\label{sgdtable1}
\begin{tabular}{|c| cc|cc|}
\hline 
Model & \multicolumn{2}{c|}{Whole Run} & \multicolumn{2}{c|}{Sample Split} \\
\hline 
 & Stat 1 & Stat 2 & Stat 1 & Stat 2 \\
\hline 
1 & 0.206 & 0.136 & 0.045 & 0.041 \\ 
2 &  0.229 & 0.169 & 0.052 & 0.050 \\ 
3 & 0.204 & 0.141 & 0.048 & 0.055 \\ 
4 & 0.227 & 0.148 & 0.052 & 0.055 \\ 
\hline
\end{tabular}
\end{table}

\nin We observe that sample split adjusts the empirical rejection rates towards the nominal rates.

The above results were obtained for $\beta_t = 0.01\,t^{-0.009}$. Next, we increase the rate to $\beta_t =0.01\, t^{-0.9}$ with an exponent closer to the limiting value of 1, equivalent to the square root speed of convergence as noted in Section 5.1. 

Table 4 shows the biases and standard deviations in Models 1-4 estimated by GCovOnline at the higher rate.
The estimates of Models 1-4 show lower bias and standard deviations by factor 10, compared to the results in Table 2.

\begin{table}[H]
\centering
\caption{Bias and SD of GCovOnline, high rate}
\label{sgdtable2}
\begin{tabular}{|c|cc|cc|cc|cc|}
\hline 
Model &  \multicolumn{2}{c|}{$\hat{\Phi}_{11}$} & \multicolumn{2}{c|}{$\hat{\Phi}_{12}$} & \multicolumn{2}{c|}{$\hat{\Phi}_{21}$} & \multicolumn{2}{c|}{$\hat{\Phi}_{22}$} \\
& Bias & SD & Bias & SD & Bias & SD & Bias & SD \\
\hline 
1 & 0.0006 & 0.0005 & 0.0008 & 0.0005 &  0.0008 & 0.0008 & 0.0006 & 0.0006\\
2 & 0.0005 & 0.0005 &  0.0007 & 0.0005 & 0.0006 & 0.0008 & 0.0004 &  0.0006\\
3 & 0.0006 & 0.0004 & 0.0008 & 0.0007 & 0.0008 & 0.0005 & 0.0006 & 0.0006 \\
4 & 0.0006 & 0.0004 & 0.0009 & 0.0005 & 0.0009  & 0.0006 & 0.0006 & 0.0005 \\
\hline
\end{tabular}
\end{table}

\nin We observe that the biases and standard deviations both decreased by the same factor, suggesting the "t-ratios" of the parameters would remain unchanged. The inference results are summarized in Table 5.

\begin{table}[H]
\centering
\caption{Empirical rejection frequencies of GCov test, high rate (nominal size 0.05)}
\label{sgdtable3}
\begin{tabular}{|c| cc|cc|}
\hline 
Model & \multicolumn{2}{c|}{Whole Run} & \multicolumn{2}{c|}{Sample Split} \\
\hline 
& Stat 1& Stat 2 & Stat 1 & Stat 2 \\
\hline 
1 & 0.209 & 0.157 & 0.051 & 0.048 \\
2 & 0.226 & 0.14 & 0.050 & 0.054 \\
3 & 0.238 & 0.17 & 0.049 & 0.056 \\
4 & 0.194 & 0.131 & 0.036  & 0.035 \\
 \hline
\end{tabular}
\end{table}

\nin By comparing Tables 5 and 3, we oberve that there are no differences between the rejection rates adjusted by sample split.

For an additional comparison, the densities of estimators obtained at the two different convergence speeds are plotted below for Model 2:

\begin{figure}[H]
\centering  
\begin{subfigure}[b]{0.4\linewidth}
\includegraphics[width=\linewidth]{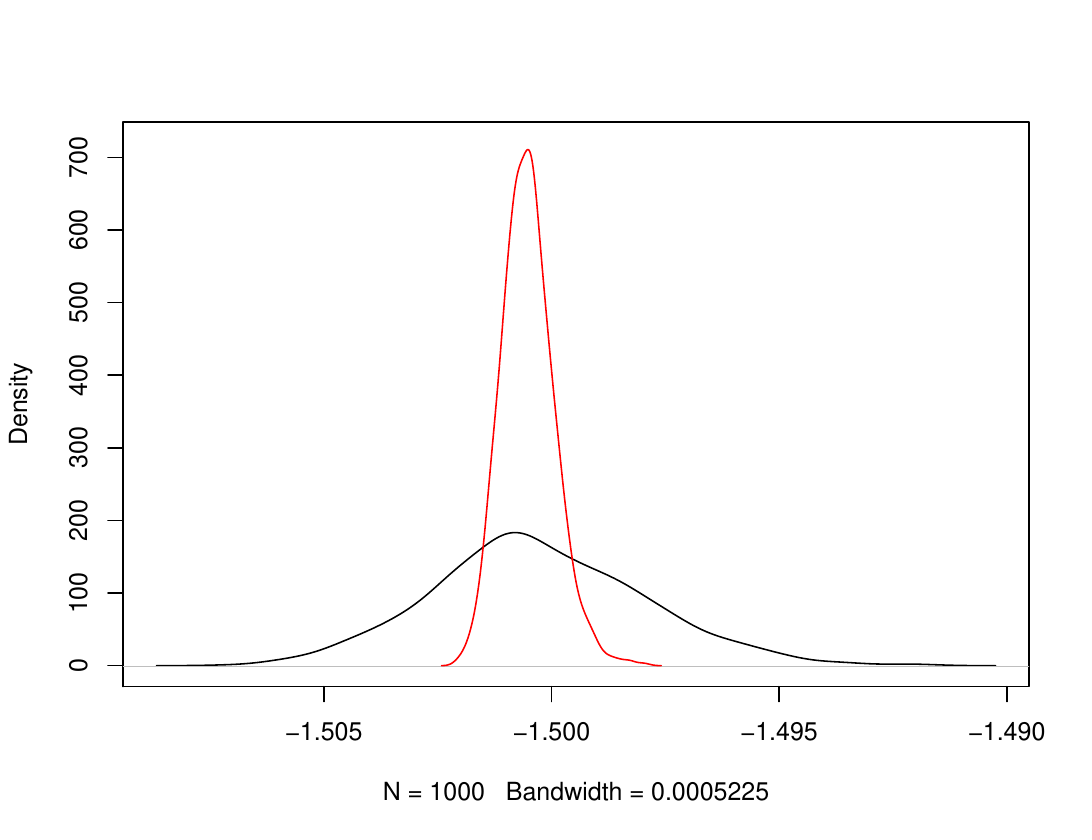}
     \caption{estimate of $\Phi_{11}$}
  \end{subfigure}
  \begin{subfigure}[b]{0.4\linewidth}
    \includegraphics[width=\linewidth]{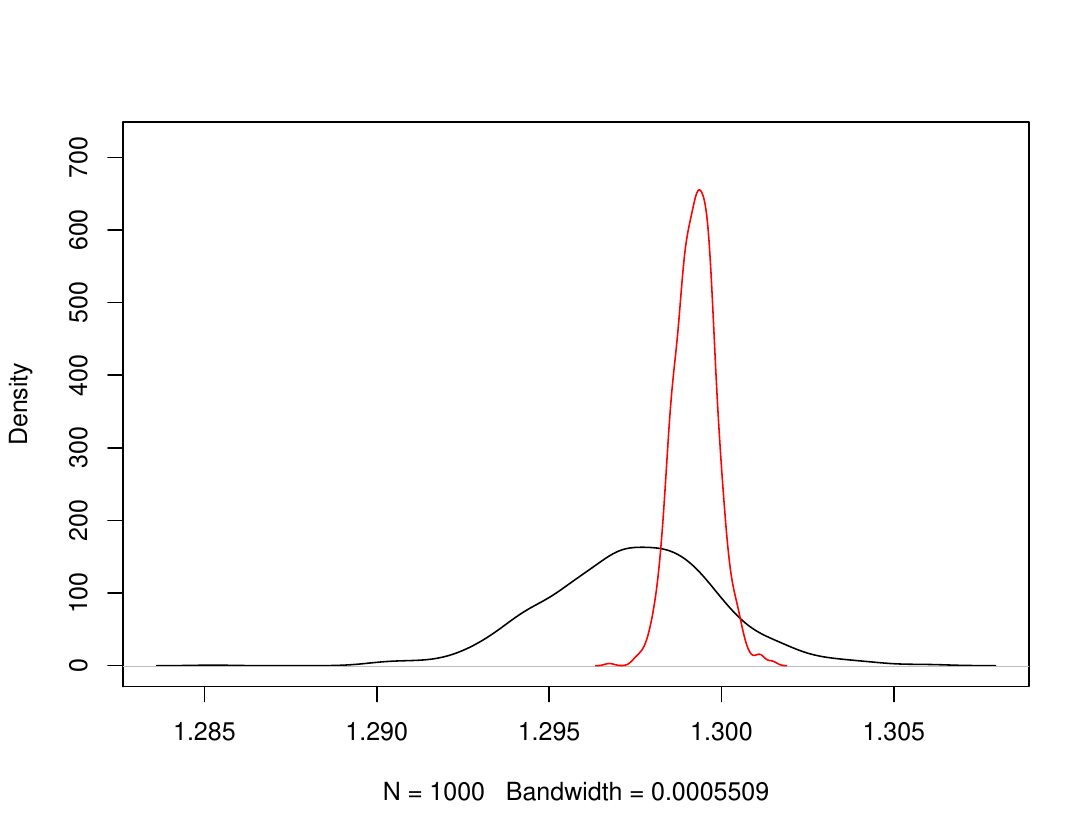}
    \caption{estimate of $\Phi_{12}$}
  \end{subfigure}
  \begin{subfigure}[b]{0.4\linewidth}
    \includegraphics[width=\linewidth]{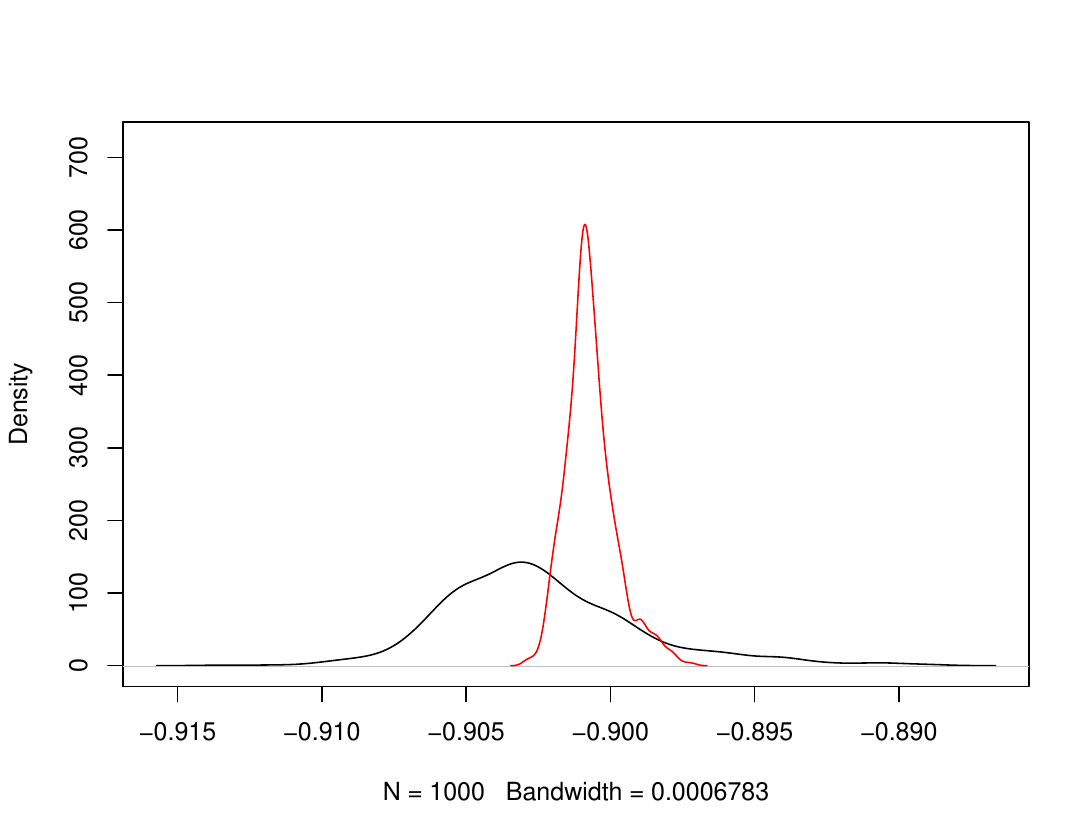}
    \caption{estimate of $\Phi_{21}$}
  \end{subfigure}
  \begin{subfigure}[b]{0.4\linewidth}
    \includegraphics[width=\linewidth]{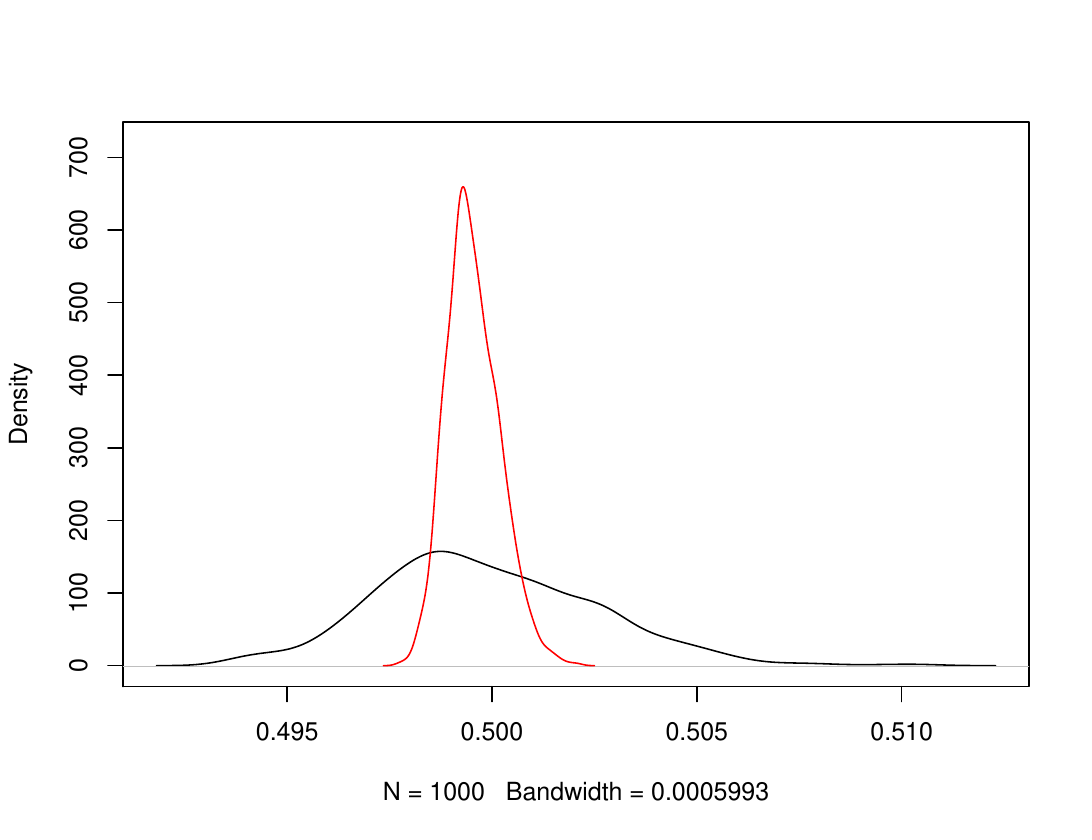}
    \caption{estimate of $\Phi_{22}$}
  \end{subfigure}
  \caption{Densities of GCovOnline Estimator of VAR Model 2 at different speeds \\
  Ths figure compares the densities of estimators at convergence rates of $t^{-0.009}$ (black line) and $t^{-0.9}$ (red line)}
 \end{figure}

%\clearpage

\subsubsection{Univariate AR(1)}

We implement the GCovOnline
for $K=1$ to estimate the parameter of a stationary Gaussian AR(1) model:

$$y_t = \rho y_{t-1} + u_t,$$

\nin where $\rho=0.5$ and $u_t \sim N(0,1)$. The GCovOnline is estimated over 500 time steps and replicated 500 times. The density of the paramater estimate $\hat{\rho}_{500}^i, i=1,...,500$ is plotted in Figure 3.

\begin{center}
\begin{figure}[h]
\centering
\includegraphics[width=12cm,angle = 0]{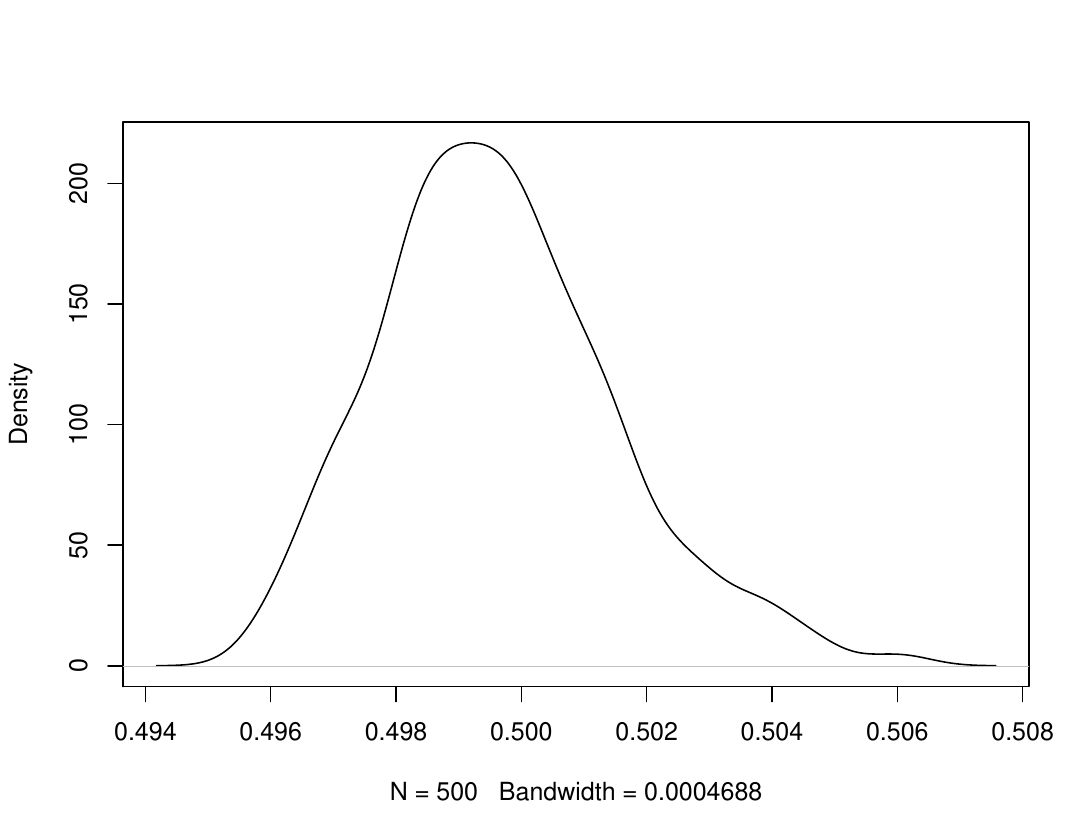}
\caption{Density of GCovOnline estimator of $\rho$}
\end{figure}
\end{center}

\nin We initialize the algorithm at 0.49 and set $\beta_t = 0.01\,t^{-0.9}$.
The mean of the GCOvOnline estimates is 0.4996 and the standard deviation is 0.0018.

Next, we test the null hypothesis of correct specification of the AR(1). We consider 500 replications of the GCov test statistics based on $H=3$ autocorrelations (statistic 1) and on $H=5$ autocorrelations (statistic 2). 
The test statistic is evaluated from the residuals computed using the parameter estimates based on 500  steps, corresponding to the entire path, and from the parameter estimate obtained after 250 steps, corresponding to the sample split. Under the null hypothesis of correct specification these statistics are distributed as $\chi^2(2)$ with the critical value of 5.991, and  $\chi^2(4)$ with the critical value of 9.488. Under the sample split approach, the asymptotic distributions of these test statistics are $\chi^2(3)$ and $\chi^2(5)$ without the correction for the degrees of freedom, i.e., with the critical values of 7.815 and 11.070 at level 0.05. The rejection frequencies based on 500 replications are:

statistic 1: sample split: 0.042 

statistic 1: all:      0.104

statistic 2: sample split:     0.044 

statistic 2: all:      0.078

We observe that the test based on the half-sample estimate has a rejection frequency close to the nominal, while the test based on the entire-sample estimate over-rejects.

In the literature, the commonly used starting value is the true value of the parameter \citep{blasques2023quasi, chen2025recurrent}.

\section{Conclusions}
This paper introduced the GCovOnline estimator for nonlinear models estimated from streaming data and the sample-split inference for the GCov applied to either stored or streaming data.

\bigskip

{\bf Declaration of AI use}

\nin The Appendix  was initially drafted with the assistance
of artificial intelligence and subsequently revised, edited, and rewritten by the authors to
ensure accuracy and relevance.

\iffalse
Figure 3 shows the density of the GCov Online estimator simulated with 500 replications over 500 steps, with the starting value of 0.5 and the learning rate coefficients $\beta=0.01 \, t^{ -0.009}$. This density is correctly centered at a parameter value of 0.5 after 500 steps.

\begin{center}
\begin{figure}
\centering
\includegraphics[width=12cm,angle = 0]{Figure2.pdf}
\caption{Density of GCov Online over 500 time steps, starting value=0.5}
\end{figure}
\end{center}
\fi

\setlength{\baselineskip}{.26in}

\bibliography{bibliography}

\newpage

\appendix
\section{ GCov Estimator and GCov Sample Split Test}

\setcounter{equation}{0}\def\theequation{A.\arabic{equation}}

\subsection*{GCov Validity}
\smallskip

\nin {\bf Assumption A.1:}

i) $\Theta$ is a compact set in a separable metric space with a non-empty interior $\bar{\Theta}$.

ii) The model is well-specified with a true value $\theta_0 \in \bar{\Theta}$.

iii) The matrices $\Gamma(h, \theta), h=1,...,H$ are continuous functions of $\theta$ on $\tilde{\Theta}$ and $\Gamma(0, \theta_0)$ is invertible.

iv) The process $(Y_t)$ is strictly stationary, geometrically ergodic with a continuous invariant distribution $\pi_{\theta_0}$.

v) $g(y; \theta)$ is measurable and invertible with respect to $y$ and continuous with respect to $\theta$, $\theta \in \tilde{\Theta}$.

vi) The components $g_j (Y_t; \theta_0), j=1, ...,J$ of  $g(Y_t; \theta_0)$ are square integrable.

vii) The transformations $g_j (Y_t; \theta), \; j=1,...,J$ satisfy the following equicontinuity condition:
$$sup_{j=1,...,J} | g_j^2 (Y_t; \theta) - g_j^2 (Y_t; \tilde{\theta})| \leq {\cal B}(Y_t) h [d(\theta, \tilde{\theta})],
\theta, \tilde{\theta} \in \Theta,$$

\nin where $d( \theta, \tilde{\theta})$ is the distance on the metric parameter space, $h(d)$ is a function that tends to 0 when $d$ tends to 0, and ${\cal B}(Y_t)$ is a sequence of non-negative variables, such that \\
$ sup_T \frac{1}{T} \sum_{t=1}^T E[{\cal B}(Y_t)] < \infty $.

\nin This set of assumptions is sufficient to prove the consistency of the proposed estimator. The equicontinuity condition corresponds to Assumption W\_LIP in \cite{andrews1992generic}, p 248. This is a stochastic Lipschitz condition on $g_j(Y; \theta)$.

\smallskip
\nin {\bf Assumption A.2:}

i) The function $g(y; \theta)$ is twice continuously differentiable with respect to $\theta$, $\theta$ in $\bar{\Theta}$.

ii) $g(Y; \theta_0)$ and $\frac{\partial g(Y; \theta_0) }{\partial \theta'}$ have finite fourth-order moments, $\frac{\partial^2 g_j (Y; \theta_0) }{\partial \theta \partial \theta'}, \; j=1,...,J$ have finite second-order moments.

\subsection*{GCov Sample Split Test}

\nin {\bf Proof of Proposition 2:} Assumptions 2 and 3 are used in the form of Assumptions A.3 and A.4 below,
which extend them from the errors to the transformed errors:

\smallskip
\nin {\bf Assumption A.3:} The transformation $a$ and function $g$ are continuously
differentiable and for some $\delta_0 > 0$,
$$
E\Big[ \sup_{||\theta - \theta_0|| \leq \delta_0} ||V_0(\theta)||^2 \Big] < \infty,
\qquad
E\Big[ \sup_{||\theta - \theta_0|| \leq \delta_0}
\Big|\Big| \frac{\partial V_0(\theta)}{\partial \theta^T} \Big|\Big|^2 \Big] < \infty.
$$

\nin {\bf Assumption A.4:} For any sequence of estimators $\theta_T^+$ with
$||\theta_T^+ - \theta_0|| = O_p(T^{-1/2})$,
$$
\frac{1}{\sqrt{T}} \sum_{t=1}^T
\big|\big| a[\hat{U}_t(\theta_T^+)] - a[\tilde{U}_t(\theta_T^+)] \big|\big|^k = o_p(1),
\;\;\; k=1,2.
$$

\nin For $a(u) = u$, Assumptions A.3 and A.4 are Assumptions 2 and 3. For $a(u) = u^2$,
Assumption A.4 is Assumption 4 of \cite{davis2025sample}.

Let $\xi_t(\theta) = \mathrm{vec}\,[V_t(\theta) V_{t-h}(\theta)']
 = V_{t-h}(\theta) \otimes V_t(\theta)$, $\xi_t = \xi_t(\theta_0)$ and
$m_t = m(U_{-\infty:t};\theta_0)$. Let ${\cal F}_t$ be the $\sigma$-algebra generated by
$\{Y_k, k \leq t\}$, which coincides with ${\cal F}_t^U$ because model (2.1) is
invertible. The estimation sample $\{1,\ldots,f_T\}$ and the test sample
$\{T-l_T+1,\ldots,T\}$ share $o_T = \max(0, f_T + l_T - T)$ observations.

\medskip
\nin By Assumption A.4 and the Cauchy--Schwarz inequality,
replacing $a[\hat{U}_t(\hat{\theta}_{f_T})]$ by $a[\tilde{U}_t]$,
$\tilde{U}_t = U_t(\hat{\theta}_{f_T})$, changes
$l_T^{1/2}\, \mathrm{vec}\, \hat{\Gamma}^a_{l_T}(h;\hat{\theta}_{f_T})$ by $o_p(1)$.
Centering at the sample mean instead of $E[a(U_t)]$ contributes a term of order
$l_T^{1/2}\, O_p(l_T^{-1}) = o_p(1)$. Hence it suffices to consider
$$\hat{\Gamma}^a_{l_T}(h;\theta) = \frac{1}{l_T} \sum_{t=T-l_T+1}^{T} V_t(\theta) V_{t-h}(\theta)'$$
\nin evaluated at $\hat{\theta}_{f_T}$.

\medskip
\nin A mean value expansion of each row around
$\theta_0$ gives
\begin{equation}\label{exp}
l_T^{1/2}\, \mathrm{vec}\, \hat{\Gamma}^a_{l_T}(h;\hat{\theta}_{f_T})
= l_T^{1/2}\, \mathrm{vec}\, \hat{\Gamma}^a_{l_T}(h;\theta_0)
+ \frac{\partial\, \mathrm{vec}\, \hat{\Gamma}^a_{l_T}(h;\bar{\theta}_T)}{\partial \theta'}\;
l_T^{1/2}\, (\hat{\theta}_{f_T} - \theta_0),
\end{equation}
\nin where $\bar{\theta}_T$ lies between $\hat{\theta}_{f_T}$ and $\theta_0$. We have
$$
\frac{\partial \xi_t(\theta)}{\partial \theta'}
= \frac{\partial V_{t-h}(\theta)}{\partial \theta'} \otimes V_t(\theta)
+ V_{t-h}(\theta) \otimes \frac{\partial V_t(\theta)}{\partial \theta'},
$$
\nin which is dominated on $\{||\theta - \theta_0|| \leq \delta_0\}$ by an
integrable function by Assumption A.3 and the Cauchy--Schwarz inequality. Since
$\hat{\theta}_{f_T} \stackrel{p}{\rightarrow} \theta_0$ by Assumption 1, the uniform
law of large numbers for strictly stationary ergodic processes implies
\begin{equation}\label{jac}
\frac{\partial\, \mathrm{vec}\, \hat{\Gamma}^a_{l_T}(h;\bar{\theta}_T)}{\partial \theta'}
\stackrel{p}{\rightarrow}
E \left[ \frac{\partial \xi_0(\theta_0)}{\partial \theta'} \right] = M_{1h}.
\end{equation}

\medskip
\nin Assumption 1 applied to the estimation sample
gives $f_T^{1/2}\, (\hat{\theta}_{f_T} - \theta_0)
= f_T^{-1/2} \sum_{t=1}^{f_T} m_t + o_p(1)$, and
$l_T / f_T \rightarrow k_{\mathrm{ra}} < \infty$ because $k_f > 0$. From
\eqref{exp} and \eqref{jac},
\begin{equation}\label{dec}
l_T^{1/2}\, \mathrm{vec}\, \hat{\Gamma}^a_{l_T}(h;\hat{\theta}_{f_T})
= A_T + B_T + o_p(1),
\qquad
A_T = \frac{1}{l_T^{1/2}} \sum_{t=T-l_T+1}^{T} \xi_t,
\quad
B_T = M_{1h}\, \frac{l_T^{1/2}}{f_T} \sum_{t=1}^{f_T} m_t .
\end{equation}

\medskip
\nin When the errors $U_t$ are iid, $V_t$ is independent
of ${\cal F}_{t-1}$ with zero mean, and $V_{t-h}$ is ${\cal F}_{t-1}$-measurable for
$h > 0$. Therefore
$$
E[\xi_t | {\cal F}_{t-1}] = V_{t-h} \otimes E[V_t] = 0,
\qquad
E[\xi_t \xi_t'] = E[V_{t-h} V_{t-h}'] \otimes E[V_t V_t']
= \Gamma^a(0;\theta_0) \otimes \Gamma^a(0;\theta_0),
$$
\nin so that $(\xi_t)$ is a stationary mds and
$\mathrm{var}(A_T) = \Gamma^a(0;\theta_0) \otimes \Gamma^a(0;\theta_0)$. By (3.2),
$(m_t)$ is a stationary mds with variance $\mathrm{var}(Q)$, hence
$\mathrm{var}(B_T) = (l_T/f_T)\, M_{1h}\, \mathrm{var}(Q)\, M_{1h}'
\rightarrow k_{\mathrm{ra}}\, M_{1h}\, \mathrm{var}(Q)\, M_{1h}'$.

\medskip
\nin For the covariance between $A_T$ and $B_T$, we have
$$
\mathrm{cov}(A_T, B_T) = \frac{1}{f_T} \sum_{t=T-l_T+1}^{T}\; \sum_{s=1}^{f_T}
E[\xi_t m_s']\, M_{1h}' .
$$
\nin Since $(\xi_t)$ and $(m_t)$ are mds with respect to the same filtration,
$E[\xi_t m_s'] = E\{ E[\xi_t | {\cal F}_{t-1}]\, m_s' \} = 0$ for $s < t$ and
$E[\xi_t m_s'] = E\{ \xi_t\, E[m_s | {\cal F}_{s-1}]' \} = 0$ for $s > t$. For
$s = t$, $E[\xi_t m_t'] = M_{2h}$ by stationarity. Only the $o_T$ dates that
belong to both samples contribute, and
$$
\mathrm{cov}(A_T, B_T) = \frac{o_T}{f_T}\, M_{2h}\, M_{1h}'
\rightarrow k_{\mathrm{ov}}\, M_{2h}\, M_{1h}' .
$$
\nin Adding $\mathrm{var}(A_T)$, $\mathrm{var}(B_T)$, $\mathrm{cov}(A_T,B_T)$ and its
transpose gives $\lim_{T \rightarrow \infty} \mathrm{var}(A_T + B_T) = \Sigma_h$ in
\eqref{sigmah}.

\medskip
\nin For any fixed vector $\lambda$,
$\lambda' (A_T + B_T) = \sum_{t=1}^{T} z_{T,t}$ with
$$
z_{T,t} = \frac{1}{l_T^{1/2}}\, \lambda' \xi_t\, \mathbf{1}\{t > T - l_T\}
+ \frac{l_T^{1/2}}{f_T}\, \lambda' M_{1h}\, m_t\, \mathbf{1}\{t \leq f_T\},
$$
\nin where $(z_{T,t}, {\cal F}_t)$ is a triangular array of martingale
differences. By the ergodic theorem,
$$\sum_{t=1}^{T} E[z_{T,t}^2 | {\cal F}_{t-1}] \stackrel{p}{\rightarrow}
\lambda' \Sigma_h \lambda,$$
\nin and the Lindeberg condition holds because $(\xi_t)$ and $(m_t)$ are strictly
stationary and square integrable, with weights of order $T^{-1/2}$. The
martingale central limit theorem and the Cram\'er--Wold device give
\eqref{thm1eq}. The same arguments applied to the stacked vector
$(\xi_t^{(1)'},\ldots,\xi_t^{(H)T})'$, $\xi_t^{(h)} = V_{t-h} \otimes V_t$, give the
joint convergence at lags $1,\ldots,H$. \hfill $\square$

\medskip
 \nin \textbf{Proof of Corollary 2}: Let $\xi_t = (\xi_t^{(1)'},\ldots,\xi_t^{(H)'})'$,
$D = (M_{11}',\ldots,M_{1H}')'$, where
$M_{1h} = \partial\, \mathrm{vec}\, \Gamma^a(h;\theta_0)/\partial \theta'$, and
$W = I_H \otimes [\Gamma^a(0;\theta_0)^{-1} \otimes \Gamma^a(0;\theta_0)^{-1}]$.
For iid errors, $E[\xi_t^{(h)} \xi_t^{(k)'}] = E[V_{t-h} V_{t-k}'] \otimes
\Gamma^a(0;\theta_0) = 0$ for $h \neq k$, so that
$\mathrm{var}(\xi_t) = W^{-1}$. The expansion (2.11), written for $H$ lags, is
$$
\sqrt{T} (\hat{\theta}_T - \theta_0) = - \Omega(\theta_0)^{-1} D' W\,
\frac{1}{\sqrt{T}} \sum_{t=1}^T \xi_t + o_p(1),
\qquad \Omega(\theta_0) = D' W D,
$$
\nin i.e. $m_t = - \Omega(\theta_0)^{-1} D' W \xi_t$, which is a mds by
Proposition 1. Then, as in (2.12),
$$
\mathrm{var}(Q) = \Omega(\theta_0)^{-1} D' W\, W^{-1}\, W D\, \Omega(\theta_0)^{-1}
= \Omega(\theta_0)^{-1},
$$
\nin and
$$
M_2 := E[\xi_t m_t'] = - W^{-1} W D\, \Omega(\theta_0)^{-1}
= - D\, \mathrm{var}(Q),
$$
\nin which is condition \eqref{cond} for $h=1,\ldots,H$. By Corollary 1 applied to
the stacked vector, $l_T^{1/2}$ times the stacked sample autocovariances is
asymptotically normal with variance
$W^{-1} + (k_{\mathrm{ra}} - 2 k_{\mathrm{ov}})\, D\, \Omega(\theta_0)^{-1} D'$. Since
$\hat{\Gamma}^a(0)$ is consistent, $\hat{\xi}_{l_T}(H)$ is asymptotically equivalent
to a quadratic form $Z' Z$, where $Z$ is Gaussian with mean zero and variance
$I + (k_{\mathrm{ra}} - 2 k_{\mathrm{ov}}) P$, and
$P = W^{1/2} D\, \Omega(\theta_0)^{-1} D' W^{1/2}$ is an orthogonal projector of
rank $dim\, \theta$. This gives \eqref{chi}. \hfill $\square$

\medskip
 \nin \textbf{Proof of Corollary 3}: In model \eqref{cm}, the Gaussian ML estimator satisfies Assumption 1 with
$m_t = - \mathrm{var}(Q)\, D_t' \Sigma^{-1} U_t$, which is the multivariate analogue of
the expansion used by \cite{davis2025sample} [Section 2.3] for the ARMA model. For
$a(u) = u$ and $n=1$, condition \eqref{cond} is verified in \cite{davis2025sample}.
We extend their argument to the multivariate framework and the two transformations.

 In model \eqref{cm},
$D_t = \partial U_t(\theta_0)/\partial \theta'$ is ${\cal F}_{t-1}$-measurable and
the Gaussian ML estimator satisfies Assumption 1 with
\begin{equation}\label{pml}
m_t = - \mathrm{var}(Q)\, D_t' \Sigma^{-1} U_t,
\qquad
\mathrm{var}(Q) = \bigl\{ E[ D_t' \Sigma^{-1} D_t ] \bigr\}^{-1}.
\end{equation}
\nin Let $\bar{A} = E[ \partial a(U_t)/\partial u' ]$, $B = E[ a(U_t)\, U_t' ]$ and
$N_h = E[ V_{-h} \otimes D_0 ]$. We have
$\partial V_t(\theta_0)/\partial \theta' = [\partial a(U_t)/\partial u']\, D_t$.
The first term of \eqref{M1h} is equal to zero because
$\partial V_{-h}(\theta_0)/\partial \theta'$ is ${\cal F}_{-h}$-measurable and
$V_0$ is independent of ${\cal F}_{-1}$ with zero mean. Since $U_0$ is independent
of $(V_{-h}, D_0)$,
$$
M_{1h} = E\Big[ \Big(I_K \otimes \frac{\partial a(U_0)}{\partial u'}\Big)
(V_{-h} \otimes D_0) \Big] = (I_K \otimes \bar{A})\, N_h ,
$$
\nin and from \eqref{M2h} and \eqref{pml},
$$
M_{2h} = - E\big[ V_{-h} \otimes ( V_0 U_0' \Sigma^{-1} D_0 ) \big]\, \mathrm{var}(Q)
= - (I_K \otimes B \Sigma^{-1})\, N_h\, \mathrm{var}(Q).
$$
\nin Hence \eqref{cond} holds if $B = \bar{A}\, \Sigma$. For the two
transformations,
$$
\bar{A} = \left( \begin{array}{c} I_n \\ 2 E[\mathrm{diag}(U_t)] \end{array} \right)
= \left( \begin{array}{c} I_n \\ 0 \end{array} \right), \qquad
B = \left( \begin{array}{c} \Sigma \\ S_3 \end{array} \right),
$$
\nin where $S_3$ is the $n \times n$ matrix with elements $E[U_{i,t}^2 U_{j,t}]$.
For Gaussian errors the third-order moments are equal to zero, $S_3 = 0$ and
$B = \bar{A}\, \Sigma$. \hfill $\square$

\setcounter{equation}{0}\def\theequation{B.\arabic{equation}}
\setcounter{assumption}{0}\def\theassumption{B.\arabic{assumption}}

\section{Consistency of GCovOnline }

Suppose Assumptions A.1-A.2 are satisfied. The proposed GCovOnline estimator follows the SGD written as:

$$\theta_t = \theta_{t-1} - \beta_t f_t(\theta_{t-1}),$$

\nin where $f_t(\theta_{t-1})$ is the gradient $\frac{\partial }{\partial \theta_j} l_t(\theta_{t-1})$ given in equation (3.13). 

\medskip
\nin \textbf{Assumption B.1:} The deterministic learning rate $(\beta_t)_{t \geq 1}$ satisfies the classical Robbins-Monro conditions \citep{robbins1951stochastic}:
\begin{equation}
    \sum_{t=1}^{\infty} \beta_t = \infty \quad \text{and} \quad \sum_{t=1}^{\infty} \beta_t^2 < \infty
\end{equation}

\medskip

\nin An infeasible SGD
would approximate the asymptotic assumption:

$$\sqrt{T}(\hat{\theta}_T-\theta_0) \approx \frac{1}{\sqrt T} \sum_{t=h}^T \sum_{h=1}^H Tr[C(\theta_0)D(h,\theta_0)'C(\theta_0) \gamma(y_t, y_{t-h}; \theta_0)]$$

\nin with the recursion:

$$\tilde{\theta}_t = \tilde{\theta}_{t-1} - \beta_t \sum_{h=1}^H Tr[C(\theta_0)D(h,\theta_0)'C(\theta_0) \gamma(y_t, y_{t-h}; \theta_0)], t=1,...,T$$

\nin in which the term under the sum is a mds. The asymptotic distribution of $\sqrt{T} (\tilde{\theta}_T - \theta_0)$ and of
$\sqrt{T} (\hat{\theta}_T - \theta_0)$ are equal. In the next step, we could consider

$$\tilde{\theta}_t = \tilde{\theta}_{t-1} - \beta_t \sum_{h=1}^H Tr[C(\theta_0)D(h,\theta_0)'C(\theta_0) \gamma(y_t, y_{t-h}; \tilde{\theta}_{t-1})], t=1,...,T$$

\nin The above recursion is an SGD, but infeasible. Then, we could use:

$$\tilde{\theta}_t = \tilde{\theta}_{t-1} - \beta_t \sum_{h=1}^H Tr[\hat{C}_T(\tilde{\theta}_{t-1}) \hat{D}_T(h,\tilde{\theta}_{t-1})' \hat{C}_T(\tilde{\theta}_{t-1}) \gamma(\underline{y_t}, \underline{y_{t-h}}; \tilde{\theta}_{t-1})], t=1,...,T.$$

This expression is not an SGD because it depends on the entire history of the process $t=1,...,T$. Since the true parameter value $\theta_0$ is unknown, we evaluate the gradient at $\theta_{t-1}$, as in equation (3.13)

$$\tilde{\theta}_t = \tilde{\theta}_{t-1} - \beta_t \sum_{h=1}^H Tr[\hat{C}_t(\tilde{\theta}_{t-1}) \hat{D}_t(h,\tilde{\theta}_{t-1})' \hat{C}_t(\tilde{\theta}_{t-1}) \gamma(y_t, y_{t-h}; \tilde{\theta}_{t-1})], t=1,2,...$$

\nin with $C_t$ and $D_t$ following the equations (3.11) and (3.12). We realize that the matrices $C_t$ and $D_t(h)$ are averages over time $t$. Hence, we update them using the average updates (3.11) and (3.12), recursively. This extends the state space as these matrices of averages need to be initialized too, in addition to $\theta_t$. The recursive updates of arithmetic averages converge at rate $1/t$ and preserve the Markov structure of the process, assumed below to be embedded in a Markovian state space (Assumption B.2). The rate $O(1/t)$ restores the optimal parametric rate $1/\sqrt{T}$ of the estimator and is completely invariant to both the initialization parameter $\theta_{0}$ and the  constant $\beta_0$ in $\beta_t = \beta_0 t^{\alpha}$.

More specifically, let $(Y_t)_{t \in \mathbb{N}}$ be a multivariate, strictly stationary, and geometrically ergodic stochastic process taking values in $\mathbb{R}^d$, with a continuous invariant probability distribution $\pi_{\theta_0}$, where $\theta_0 \in \Theta \subset \mathbb{R}^p$ is the true parameter vector. 

We examine the strong consistency (almost sure convergence) of the parameter vector $\theta_t \in \mathbb{R}^p$ generated by the Stochastic Gradient Descent (SGD) using the approach of  Benveniste et al. (1990).
The approach relies on rewriting the SGD by distinguishing its average and a random error term:

$$\theta_t = \theta_{t-1} + \beta_t \bar{f}(\theta_{t-1}) + \beta_t e_t$$

\nin where $\bar{f}(\theta_{t}) = E_{\pi_{\theta_0}}[f_t(\theta)]$ is the mean field, i.e., a deterministic function  evaluated under the stationary distribution of the data $\pi_{\theta_0}$ and $e_t = f_t(\theta_{t-1}) - \bar{f}(\theta_{t-1}) $ is a random noise. We will show that in the limit
the Ordinary Differential Equation satisfies:

$$\frac{d \theta(\tau)}{d \tau} = \bar{f}(\theta_{\tau})$$

\nin where $\tau$ denotes the continuous time aligned with the iteration steps.

To establish almost sure convergence $\theta_t \xrightarrow{a.s.} \theta_0$, we introduce the following assumptions:

\medskip
\nin \textbf{Assumption B.2:} The data process $(Y_t)$ is Markov, or embedded in a Markovian state space that is geometrically ergodic \citep{meyn2012markov}. There exists a constant $\rho \in (0,1)$ and a function $C(y) \geq 0$ such that for any measurable function $\psi \in L^2$ bounded by a drift function $V(y)$, the transition kernel $P^t$ satisfies:
\begin{equation}
    | \,E[ \psi(Y_t) \mid Y_0 = y ] - \int \psi(z) \pi_{\theta_0}(dz) \,| \leq C(y) \rho^t V(y)
\end{equation}

\medskip
\nin \textbf{Assumption B.3:} The mean field vector $\bar{f}(\theta)$, defined as the expectation under the stationary measure:
\begin{equation}
    \bar{f}(\theta) := E_{\pi_{\theta_0}}[f_t(\theta)] = \int f_t (\theta) \pi_{\theta_0}(dy)
\end{equation}
is locally Lipschitz continuous; i) $f_t (\theta)$ is continuously differentiable with respect to $\theta$, and ii) its growth is bounded uniformly by the ergodic drift function $V(y)$ [Part II, Chapter 2 of \cite{benveniste2012adaptive}].

\medskip
\nin \textbf{Assumption B.4:} There exists a continuously differentiable scalar function $V: \mathbb{R}^p \to \mathbb{R}^+$ acting as a strict Lyapunov function for the mean field \citep{kushner1978stochastic} such that:
\begin{enumerate}
    \item[i)] $V(\theta) > 0$ for all $\theta \neq \theta_0$, and $V(\theta_0) = 0$.
    \item[ii)] $\lim_{\|\theta\| \to \infty} V(\theta) = \infty$.
    \item[iii)] $\langle \nabla V(\theta) , \bar{f}(\theta) \rangle < 0$ for all $\theta \neq \theta_0$.
\end{enumerate}

\nin Condition iii) ensures that the mean field $\bar{f}(\theta) $ points in the direction where $V(\theta)$ decreases, so that $\theta_0$
 is a global asymptotic equilibrium. In practice $V(\theta) = ||\theta-\theta_0||^2$ is often used.

\medskip
\nin \textbf{Assumption B.5:}  Under the i.i.d. property of $U_t = g(Y_t, \theta_0)$, the true parameter $\theta_0$ is the unique minimizer of the autocovariance-based objective, yielding the unique identification condition:
\begin{equation}
    \bar{f}(\theta) = 0 \iff \theta = \theta_0
\end{equation}

\nin Because $f_t(\theta)$ involves the recursive matrix inverse sequence, stability requires additional assumptions on the denominator of the Sherman-Morrison update.

\medskip
\nin \textbf{Assumption B.6:}  The quadratic form in the denominator of the Sherman-Morrison update \eqref{eq:sherman_morrison} is uniformly bounded away from zero, and the minimum eigenvalue of the inverse tracker remains strictly positive almost surely:
\begin{equation}
    \inf_{\theta \in \Theta} \left( 1 + g(Y_t; \theta)' C_{t-1}(\theta) g(Y_t; \theta) \right) \geq 1 + \epsilon > 1, \quad \text{and} \quad \inf_{\theta \in \Theta} \lambda_{\min}\left(C_t(\theta)\right) \geq \delta > 0 \quad a.s.
\end{equation}
This ensures that the updating with a term of rank 1 in \eqref{eq:sherman_morrison} does not degenerate and that the matrix operations in (3.12) stay uniformly bounded during execution.

Because $Y_t$ is serially correlated, the noise sequence defined by:
$$
    e_t(\theta) := f_t(\theta) - \bar{f}(\theta) 
$$
is not a martingale difference sequence when $\theta \neq \theta_0$. To circumvent this problem, we use the geometric ergodicity of $Y_t$ to find a solution to Poisson's Equation following the framework given in [Part II, Theorem 1 of \cite{benveniste2012adaptive}] that decomposes the noise into a martingale difference and a negligible remainder. 

Since $g(Y_t, \theta)$ is continuously differentiable and $Y_t$ is geometrically ergodic with a continuous invariant distribution, the matrix-valued functions $D_t(h, \theta_{t-1})$ and the Sherman-Morrison updates of $C_t$ in $f_t$ satisfy an explicit Poisson equation.  It follows that there exists
function $\hat{H}(y, \theta)$ such that: 

$$
    e_t(\theta) := H(Y_t; \theta) - \bar{f}(\theta) 
$$

\nin and for a fixed $\theta$, we can define a function $\hat{H}(y; \theta)$ satisfying a functional equation:

\begin{equation}\label{eq:poisson}
\hat{H}(y; \theta) - P\hat{H}(y; \theta) = H(y; \theta) - \bar{f}(\theta)
\end{equation}

\nin which can be interpreted as

$$
    \hat{H}(y,\theta) - P\hat{H}(y, \theta) = f_t(\theta) - \bar{f}(\theta)
$$
where $P \hat{H}(y, \theta) = E[ \hat{H}(Y_{t+1}, \theta)| Y_t = y ]$. 
Under the assumption of geometric ergodicity, a well-behaved solution is obtained by expanding $\hat{H}(Y_t, \theta)$ (Neumann series expansion):
\begin{equation}
    \hat{H}(Y_t, \theta) = \sum_{k=0}^{\infty} E \left[ H_{t+k} \theta) - \bar{f}(\theta) | \; Y_t\right] = \sum_{k=0}^{\infty} E \left[ f_{t+k} \theta) - \bar{f}(\theta) | \; Y_t\right]< \infty \;\mbox{a.s.}
\end{equation}
where geometric decay rate  $O(\rho^t)$ of the underlying Markov transition kernel $P^t$ ensures that the Neumann series solution converges absolutely \citep{meyn2012markov}.

Proof of consistency:

We use the Robbins-Monro Decomposition mentioned earlier, i.e., the decomposition of the SGD algorithm update into its deterministic mean field and noise components \citep{robbins1951stochastic}:

\begin{equation}
    \theta_t = \theta_{t-1} + \beta_t \bar{f}(\theta_{t-1}) + \beta_t e_t(\theta_{t-1})
\end{equation}

\nin and substitute Poisson's equation \eqref{eq:poisson} evaluated at the random trajectory $(Y_t, \theta_{t-1})$ into the noise term [Part II, Chapter 2 of \cite{benveniste2012adaptive}].
\begin{align}
   e_t(\theta_{t-1}) &= \hat{H}(Y_t, \theta_{t-1}) - P\hat{H}(Y_t, \theta_{t-1}) \nonumber \\
    &= \left[ \hat{H}(Y_t, \theta_{t-1}) - P\hat{H}(Y_{t-1}, \theta_{t-1}) \right]+ \left[ P\hat{H}(Y_{t-1}, \theta_{t-1}) - P\hat{H}(Y_t, \theta_{t-1}) \right] \\
    &=\Delta M_t + \Delta R_t
\end{align}

\nin $\Delta M_t$ is a martingale difference sequence with respect to the filtration $\mathcal{F}_t = \sigma(Y_t, Y_{t-1}, \dots)$. Since $\sum \beta_t^2 < \infty$, the series $\sum \beta_t \Delta M_t$ converges almost surely by Doob's Martingale Convergence Theorem \citep{hall2014martingale}.
$\Delta R_t$ is a remainder term. It is bounded by Abel summation due to the smooth continuous differentiability of $g(Y_t, \theta)$, the recursive stability of the inverse $C_t$, and the fact that  $||\theta_t - \theta_{t-1}|| = O(\beta_t)$) [Theorem 2.2, Chapter 4 of \cite{kushner2003stochastic}].
As a consequence, the noise cancels out asymptotically:
\begin{equation}
    \lim_{T \to \infty} \sum_{t=1}^{T} \beta_t e_t(\theta_{t-1}) < \infty \quad a.s.
\end{equation}

\nin Next, we use the Lyapunov function $V(\theta)$ from Assumption B.4,:
\begin{equation}
    V(\theta_t) \leq V(\theta_{t-1}) + \beta_t \langle \nabla V(\theta_{t-1}) , \bar{f}(\theta_{t-1}) \rangle + \beta_t \langle \nabla V(\theta_{t-1}) , e_t(\theta_{t-1}) \rangle + O(\beta_t^2)
    \end{equation}
and apply the Robbins-Siegmund Supermartingale Theorem \citep{robbins1971convergence} to this inequality, to find that $V(\theta_t)$ converges almost surely to a finite random variable, which implies that the parameter sequence is bounded:
\begin{equation}
    \sup_{t \geq 0} \|\theta_t\| < \infty \quad a.s.
\end{equation}

From the Kushner-Clark Theorem [Theorem 2.3.1]\citep{kushner1978stochastic}, it follows that in the continuous-time that bounded sequence $(\theta_t)_{t \geq 0}$ satisfies asymptotically the limit Ordinary Differential Equation (ODE) mentioned earlier:
\begin{equation}
    \frac{d \theta(\tau)}{d \tau} = \bar{f}(\theta(\tau))
\end{equation}
By Assumption B.4, $\theta_0$ is the unique globally asymptotically stable equilibrium of this system. As $\tau \rightarrow \infty$, $\frac{d \theta(\tau)}{d \tau} \rightarrow 0 \iff \bar{f}(\theta(\infty))=0$. From the identification condition it follows that $\theta_0=\theta(\infty)$.
Therefore, by the ODE method for stochastic approximations \citep{ljung1977analysis, kushner1978stochastic}, the discrete sequence must converge to this unique equilibrium:
\begin{equation}
    \lim_{t \to \infty} \theta_t = \theta_0 \quad a.s.
\end{equation}
This completes the proof of strong consistency.

If the process is Markov of order $p$, 
and the transformation depends on a fixed number of lags $p$, the proof structure is fully preserved, as shown below.

Let $(Y_t)_{t \in \mathbb{N}}$ be a geometrically ergodic Markov chain on a state space $\mathcal{Y}$. Let us denote by vector $X_t \in \mathcal{Y}^{p+1}$ the vector:
\begin{equation}
    X_t = \begin{bmatrix} Y_t \\ Y_{t-1} \\ \vdots \\ Y_{t-p} \end{bmatrix}
\end{equation}
The transition kernel $P$ of sequence $X_t$ remains strictly Markov. Moreover, geometric ergodicity is an invariant property under finite cartesian products. If $(Y_t)$ contracts at rate $\rho \in (0,1)$, there exists a modified drift function $V(X)$ such that:
\begin{equation}
    | E[ \psi(X_t) \mid X_0 = x ] - \int \psi(z) \pi (d z) | \leq C(x) \rho^{t-p} V(x)
\end{equation}

Because $X_t$ forms a stable, geometrically ergodic Markov chain, we can rewrite and solve the Poisson's equation in the expanded tensor space:
\begin{equation}
    \hat{H}(X_t, \theta) - P\hat{H}(X_t, \theta) = f_t(\theta) - \bar{f}(\theta)
\end{equation}
The Neumann series decays exponentially $O(\rho^{t-p})$ and hence converges absolutely. The martingale difference decomposition into ($\Delta M_t$) and the remainder and the matrix Taylor expansions for the remainder ($\Delta R_t$) follow exactly as in the Markov of order 1 case given above.

\bigskip

\section{ Asymptotic Normality of GCovOnline }

Once almost sure consistency is established ($\theta_t \xrightarrow{a.s.} \theta_0$), we can characterize the asymptotic distribution of the error. 

Let $J = \nabla_\theta \bar{f}(\theta_0)$ be the $K \times K$ deterministic Jacobian matrix of the mean field evaluated at the true parameter. We assume $J$ is Hurwitz (all its eigenvalues have negative real parts), which ensures the local stability of the system around $\theta_0$ [\cite{benveniste2012adaptive}].

\nin Because $U_t = g(Y_t, \theta_0)$ is an i.i.d. sequence, the dependence in the noise disappears at the true parameter $\theta_0$. The variance matrix of the innovation field is defined as:
\begin{equation}
    \Sigma = E_{\theta_0} \left[ f_t(\theta_0) f_t(\theta_0)' \right]
\end{equation}
Since $U_t$ is i.i.d., $E_{\theta_0}[f_t(\theta_0)f_s(\theta_0)'] = 0$ for all $t \neq s$. Hence, the long-run variance matrix is reduced to this expected outer product of the matrix traces.

By  a continuous-time linearization of the algorithm around $\theta_0$, the online estimator satisfies the following functional central limit theorem  [\cite{benveniste2012adaptive}, \cite{kushner2003stochastic} ]:

Suppose Assumptions B.1-B.4 hold, $J$ is stable, and $\beta_t = t^{-1}$. Then, as $t \to \infty$:
\begin{equation}
    \sqrt{t} (\theta_t - \theta_0) \xrightarrow{\mathcal{D}} \mathcal{N}(0, \Omega)
\end{equation}
where the asymptotic covariance matrix $\Omega$ is the unique solution to the continuous Lyapunov equation [Polyak and Juditsky (1992) ]:
\begin{equation}
    \left( J + \frac{1}{2}I \right) \Omega + \Omega \left( J + \frac{1}{2}I \right)' = -\Sigma
\end{equation}

{\it Preliminary proof:}
We perform a Taylor expansion of the mean field around $\theta_0$: $\bar{f}(\theta_{t-1}) = J(\theta_{t-1} - \theta_0) + O(\|\theta_{t-1} - \theta_0\|^2)$. Let $X_t = \sqrt{t}(\theta_t - \theta_0)$. The recursion can be rewritten as:
\begin{equation}
    X_t = \left( I + \frac{1}{t}\left(J + \frac{1}{2}I\right) \right) X_{t-1} + \frac{1}{\sqrt{t}} \Delta M_t + o_p(1)
\end{equation}
Because $\Delta M_t$ is a martingale difference sequence with conditional variance equal to $\Sigma$ at $\theta_0$, the result follows from the Martingale Central Limit Theorem [\cite{hall2014martingale}], where the variance matrix is the solution of the Lyapunov matrix equation.
QED

In practice, the Stochastic Gradient Descent (SGD) with a steep step-size of $\beta_t = \beta_0 t^{-1}$ makes the asymptotic variance  sensitive to the choice of $\beta_0$. If $J + \frac{1}{2}I$ is unstable, the algorithm can have slow convergence or numerical instability[\cite{toulis2017asymptotic}].

To achieve optimal statistical efficiency (optimal convergence rate), we use the Polyak-Ruppert averaging: We set the step size $\beta_t = \beta_0 t^{-\alpha}$ with $\alpha \in (0.5, 1)$ and define the averaged estimator $\bar{\theta}_t$ as the arithmetic mean of estimators from previous iterations:
\begin{align}
    \theta_t &= \theta_{t-1} + \beta_t \frac{\partial}{\partial \theta}l_t(\theta_{t-1}) \\
    \bar{\theta}_t &= \frac{1}{t} \sum_{i=1}^t \theta_i = \bar{\theta}_{t-1} - \frac{1}{t}(\bar{\theta}_{t-1} - \theta_t)
\end{align}

The averaged estimator satisfies the following optimal Central Limit Theorem:
By Polyak-Ruppert efficiency [\cite{polyak1992acceleration}, \cite{ruppert1988efficient}] it follows that if $\beta_t = \beta_0 t^{-\alpha}$ for $\alpha \in (0.5, 1)$, the averaged estimator is asymptotically normally distributed:
\begin{equation}
    \sqrt{t} (\bar{\theta}_t - \theta_0) \xrightarrow{\mathcal{D}} \mathcal{N}(0, \bar{\Omega})
\end{equation}
where the optimal asymptotic variance matrix $\bar{\Omega}$:
\begin{equation}
    \bar{\Omega} = J^{-1} \Sigma (J^{-1})'
\end{equation}

\nin which, theoretically, could simplify to $\bar{\Omega} = J^{-1}$ if $\Sigma = J^{-1}$ for the maximum likelihood or GCov estimators. This represents the theoretical lower bound for stochastic approximation, which eliminates the dependence of the variance on $\beta_0$ and the expansion term of the identity matrix.

%\bibliography{bibliography.bib}

\end{document}